\documentclass[10pt,conference]{IEEEtran}

\usepackage{url}
\makeatletter
\g@addto@macro{\UrlBreaks}{\UrlOrds}
\makeatother
\def\UrlBreaks{\do\/\do-}

\usepackage{epsfig,endnotes}
\usepackage{capt-of}
\usepackage{tcolorbox}
\usepackage{xspace}
\usepackage{graphicx}
\usepackage{etoolbox}
\usepackage{booktabs}
\usepackage{multirow}
\usepackage{makecell}
\usepackage{array}
\usepackage{balance}
\usepackage{amsmath,amssymb}
\usepackage{enumitem}
\usepackage{tikz}
\usepackage{placeins}
\usepackage{dblfloatfix}
\usetikzlibrary{positioning,fit,arrows.meta}
\usepackage{booktabs}
\usepackage{tabularx}
\usepackage{multirow}
\usepackage{url}
\usepackage[colorlinks=true, citecolor=blue, linkcolor=blue, urlcolor=blue]{hyperref}
\usepackage{threeparttable}
\usepackage{siunitx}
\newcommand{\bugOldEverything}{14\xspace}

\newcommand{\bugViolate}{5\xspace}

\newcommand{\totalRule}{88\xspace}

\newcommand{\totalTarget}{3\xspace}
\newcommand{\totalInstruction}{1\xspace} 
\newcommand{\totalCsr}{2\xspace}
\newcommand{\theName}{\code{SFENCE.VMA}, \code{satp}, and \code{scounteren}\xspace}

\newcommand{\bugNew}{44\xspace}
\newcommand{\bugNewQemu}{10\xspace}
\newcommand{\bugNewRvvm}{11\xspace}
\newcommand{\bugNewRenode}{23\xspace}

\newcommand{\totalCsrEverything}{\num{241}\xspace}
\newcommand{\totalInstructionEverything}{\num{1173}\xspace}
\newcommand{\totalRuleEverything}{\num{11876}\xspace}
\newcommand{\totalQemuEverything}{\num{10461}\xspace}

\newcommand{\totalRvvmEverything}{\num{5212}\xspace}
\newcommand{\totalRenodeEverything}{\num{7893}\xspace}

\newcommand{\sys}{\textsc{OculusISA}\xspace}
\newcommand{\fullsys}{\textsc{Specification-Guided Detection of ISA Conformance Bugs in RISC-V Emulators}\xspace}

\newcommand{\code}[1]{\texttt{#1}}

\newcommand{\mmode}{{\em M-mode}\xspace}
\newcommand{\smode}{{\em S-mode}\xspace}
\newcommand{\umode}{{\em U-mode}\xspace}

\newcommand{\theURL}{\url{https://github.com/ASTERISC-Release/OculusISA}}

\newcommand{\totalRuleExpandedValidation}{408\xspace} 
\newcommand{\totalTargetExpandedValidation}{8\xspace} 

\usepackage[T1]{fontenc}

\newcommand{\cc}[1]{\mbox{\texttt{#1}}}

\input{code/fmt}

\def\Snospace~{\S{}}

\usepackage{courier}
\usepackage[all]{nowidow}

\newif\ifdraft\drafttrue
\newif\ifnotes\notestrue
\ifdraft\else\notesfalse\fi

\input{glyphtounicode}
\newcolumntype{R}[1]{>{\raggedleft\let\newline\\\arraybackslash\hspace{0pt}}p{#1}}

\newcommand{\squishlist}{
\begin{itemize}[noitemsep,nolistsep]
  \setlength{\itemsep}{-0pt}
}
\newcommand{\squishend}{
  \end{itemize}
}

\usepackage{tikz}

\newcommand*\WC[1]{%
\begin{tikzpicture}[baseline=(C.base)]
\node[draw,circle,inner sep=0.2pt](C) {#1};
\end{tikzpicture}}

\usepackage{xstring}
\newcommand{\PP}[1]{
\vspace*{1.2pt}
\noindent{\bf \IfEndWith{#1}{.}{#1}{#1.}}
}

\newcommand{\CC}[1]{
\vspace*{1.2pt}
\textit{\IfEndWith{#1}{.}{#1}{#1.}}
}

\newcommand*\WCC{%
\begin{tikzpicture}[baseline=-0.7ex]
\node[draw,circle,radius=0.2pt](C){};
\end{tikzpicture}}

\newcommand*\FC{%
\begin{tikzpicture}[baseline=-0.7ex]
\node[draw,circle,fill=gray,radius=0.05pt](C){};
\end{tikzpicture}}

\usepackage{pifont}

\usepackage{etoolbox}

\makeatletter
\patchcmd{\ttlh@hang}{\parindent\z@}{\parindent\z@\leavevmode}{}{}
\patchcmd{\ttlh@hang}{\noindent}{}{}{}
\makeatother

\usepackage{tcolorbox}
\newtcolorbox{mybox}
{
  before skip=2mm,
  boxsep=0.5mm,
  top=1mm,
  bottom=1mm,
}

\newenvironment{packeditemize}{
\begin{list}{$\bullet$}{
\setlength{\itemsep}{2pt}
\setlength{\labelwidth}{8pt}
\setlength{\leftmargin}{10pt}
\setlength{\labelsep}{3pt}
\setlength{\listparindent}{\parindent}
\setlength{\parsep}{1.5pt}
\setlength{\parskip}{1.5pt}
\setlength{\topsep}{1.5pt}}}{\end{list}}

\usepackage{amsmath,amsopn,amsthm}
\usepackage{booktabs}
\usepackage{subcaption}
\usepackage{endnotes}
\usepackage{microtype}
\usepackage{xspace}
\usepackage{graphicx}
\usepackage{titlesec}

\usepackage{fp}
\usepackage[binary-units,mode=text]{siunitx}
\usepackage{balance}

\begin{document}
\title{\fullsys}


\author{Submission \#4275}

\date{}

\author{
\IEEEauthorblockN{
Theodorus Wensan Februanto, Liangyi Huang, Xusheng Xiao, and Adil Ahmad
}
\IEEEauthorblockA{
\textit{School of Computing and Augmented Intelligence} \\
\textit{Arizona State University} \\
Tempe, USA \\
\{tfebruan, lhuan139, xxiao8, adil.ahmad\}@asu.edu
}
}

\maketitle
\thispagestyle{empty}
\sloppy

\begin{abstract}
Instruction Set Architecture (ISA) emulators simulate the architectural behavior of physical CPUs for prototyping and testing. As substitutes for real hardware, deviations from ISA specifications can lead to serious downstream consequences, including security vulnerabilities from incorrectly validated firmware behavior. Existing approaches for detecting ISA conformance bugs rely primarily on white-box techniques, but their lack of specification awareness limits coverage and often requires substantial resources, such as physical hardware as an oracle.


Recognizing these limitations, we propose \sys, a specification-guided black-box framework that leverages an agentic workflow to detect ISA conformance bugs. 
The framework first performs structured retrieval of architectural specifications from ISA manuals and transforms them into a formal representation that can be machine-checked and iteratively refined by agents. 
Based on these rules, it generates test cases via a state-guided synthesis process built on a shared test harness design. Subsequent stages further refine both the extracted specifications and generated tests to improve coverage and accuracy. 
In a RISC-V case study, \sys outperforms baseline agentic workflows in specification coverage, test accuracy, detection effectiveness, and cost efficiency. 
It also uncovers \bugNew new ISA conformance bugs in widely used emulators, including QEMU, RVVM, and Renode, demonstrating its practical utility.
%

%
\end{abstract}

\section{Introduction}
\label{s:intro}

Emulators such as QEMU~\cite{qemu-system-emulation}, RVVM~\cite{rvvm}, and Renode~\cite{renode} simulate the instruction set architecture (ISA), the abstract interface between a processor’s hardware and software, encompassing instructions, registers, and privileged modes.
Such emulators are used for prototyping new hardware features, as well as software validation and testing on upcoming (pre-silicon) hardware in critical scenarios~(\autoref{s:background}).
Taking the RISC-V ISA for instance, ISA emulators are being actively used for prototyping and testing firmware on security co-processors (e.g., OpenTitan~\cite{opentitan_qemu_2}), hardware features in defense industry-focused processors (e.g., CHERI), and testing next-generation space-flight computing programs based on RISC-V CPU designs by both US and European space agencies~\cite{nasa_hpsc_faq}.
%



In all these scenarios, it is important for ISA emulators to be {conformant}---represent the correct behavior or {\em specification} of the hardware component being emulated. 
Unfortunately, modern ISAs are large, modular, and continuously evolving~\cite{riscv_isa_manual}. Therefore, we observe that system emulators routinely fail in representing the correct behavior, resulting in so-called {\em ISA conformance} bugs~\cite{qemu_mstatus_tw_tsr_2020}.
%
%
Such bugs are often subtle: the emulator typically does not crash, and the incorrect behavior may only appear downstream (e.g., when under-test software is ported to real hardware). 
Given that ISA emulators are used to test and develop software for security and safety-critical settings, such bugs can have significant real-world consequences.
%


\begin{table}[t]
    \centering
        \caption{
        Comparison between our work and prior systems. 
        }
        \label{tab:existing}
    \resizebox{.99\columnwidth}{!}{

\begin{tabular}{ll@{\hspace{0.7em}}l@{\hspace{0.2em}}l@{\hspace{0.2em}}l@{\hspace{0.2em}}ll}
    \toprule
    \multirow{2.5}{*}{\parbox{1.4cm}{\bf System}} & \multirow{2.5}{*}{\parbox{1.4cm}{\bf Approach}} &  \multicolumn{3}{@{}c}{\textbf{Requirem.}} & \multirow{2.5}{*}{\parbox{1.4cm}{\bf Specification Coverage}}  \\
    \cmidrule(r){3-5}
    & & \textbf{GE} & \textbf{AL} & \textbf{PH}  \\
    \midrule
    Fast-/PokeEmu~\cite{fastpokeemu,path} & Symbolic Execution & \FC & \WCC & \FC  & Low/Med\\
    Examiner/-Pro~\cite{examiner,examiner-pro} & Symbolic Execution & \WCC & \FC & \FC  & Low/Med \\
    K/EmuFuzzer~\cite{emufuzzer,kemufuzzer} & Protocol-Based Fuzzing & \WCC & \WCC & \FC & Low \\
    vCPU validation~\cite{amit} & GE-Guided Fuzzing & \FC & \WCC & \WCC  & Low \\
    SearchSYS~\cite{enhancing} & LLM-Assisted Fuzzing & \WCC & \WCC & \FC & Med \\
    \midrule
    \textbf{\sys} (our work) & LLM-Assisted FSSR/HSGT & \WCC & \WCC & \WCC & High \\
    \bottomrule
\end{tabular}

}
    \begin{tablenotes}
        \scriptsize
        \item[\textbf{1}]
        {\scriptsize {\bf GE}: "Golden Emulator",
        {\bf AL}: "Architectural Language",  
        {\bf PH}: "Physical Hardware"}\\
        {FSSR} $\rightarrow$ "Formalized Structured Specification Retrieval"~(\autoref{s:design:specification})\\
        {HSGT} $\rightarrow$ "Harnessed State-Guided Testing"~(\autoref{s:design:testcase})
\end{tablenotes}

\end{table}

Existing ISA conformance bug detectors rely on {\em white-box} techniques that lack specification awareness, resulting in limited coverage and often imposing non-trivial requirements (e.g., see~\autoref{tab:existing}).
Some detectors~\cite{path,examiner,examiner-pro} rely on symbolic execution of either a {\em high-fidelity} emulator or architectural language, which our experiments~(\autoref{case-study}) indicate can only recover and test a small subset of specification rules.
Others~\cite{emufuzzer,kemufuzzer,amit} rely on coverage-guided or random protocol-based fuzzing which fails to test complex specification rules.
Recent work~\cite{enhancing} improves fuzzing seeds by relying on a large language model (LLM), but our experiments indicate that even an advanced agentic LLM approach can only retrieve less than {30$\%$} of ISA specification rules, limiting the scope of generated seeds.
Moreover, all prior work requires either a golden emulator or physical hardware for the test oracle, which is unavailable in many settings.

To address this pressing issue, we present \sys, a specification-guided framework for detecting ISA conformance bugs in emulators~(\autoref{s:design}). The framework does not rely on golden references or a dedicated architectural language; instead, it directly extracts ISA specifications from natural-language ISA manuals in a structured manner, enabling \textit{specification-driven testing with high coverage}.

However, both extracting precise ISA specifications and generating corresponding test cases introduce two fundamental challenges. \textit{First}, although ISA manuals fully specify architectural behavior in natural language, unconstrained LLM reasoning struggles to synthesize complex conditions and relationships that are distributed across the documentation. As a result, it often produces specification artifacts in formats that are not suitable for correct test generation. \textit{Second}, even when approximate rules are available, directly generating test cases from them is highly error-prone, since it requires synthesizing complex execution kernels from assembly instructions, which often leads to low-fidelity or incorrect tests.

To overcome these challenges, \sys introduces two key novel techniques. To address the first challenge, we propose \textit{Formalized Structured Specification Retrieval}. Rather than producing ad hoc natural-language rules, the system encodes specifications in a formal architectural representation that is machine-checkable and supports iterative refinement. To construct these representations, \sys first builds an architectural knowledge base from ISA manuals and other official sources, and then derives formal specifications through a structured retrieval process that combines pattern matching with semantic retrieval over this knowledge base.

To address the second challenge, \sys introduces \textit{Harnessed State-Guided Testing}. Instead of delegating the full responsibility of test environment setup and execution to LLM agents, we design a shared test harness capable of evaluating complex specification rules across multiple privilege modes. This harness is implemented once using existing operating system kernel codebases and reused across all tests. Given this infrastructure, \sys constructs per-rule test cases through a planning stage that models each test as a state transition problem, and then generates assembly snippets corresponding to individual state transitions.

We implement \sys for RISC-V ISA emulators and evaluate it on QEMU~\cite{qemu}, RVVM~\cite{rvvm}, and Renode~\cite{renode}~(\autoref{s:implementation}--\autoref{s:evaluation}). 
Our evaluation indicates that \sys shows 3.3$\times$ higher specification recall and 1.7$\times$ higher precision compared to a baseline agentic workflow.
Additionally, the framework generates concrete test cases and environments for each specification, improving test case correctness by {1.8$\times$} compared to the baseline.
Combined, these aspects allowed \sys to uncover \bugNew new ISA conformance bugs in these emulators, with an estimated 2.5$\times$ better bug detection effectiveness compared to the baseline.
Despite this, \sys was also at least an order of magnitude more cost-effective than the baseline.
Our artifacts can be accessed at \theURL.

{Beyond the aforementioned results and discovered bugs in RISC-V ISA emulators, our work makes two generalizable contributions. First, we demonstrate that structured agentic (LLM) workflows can retrieve ISA specifications and generate executable test cases directly from natural-language manuals, without requiring a golden emulator or complete architectural-language model. Second, we show that ISA domain-specific engineering is essential for improving the accuracy and coverage of these workflows. In particular, structured architectural metadata, formalized specification rules, reusable execution harnesses, and state-guided generation address limitations that general-purpose LLM agents cannot reliably overcome.}

\section{Background}
\label{s:background}

\subsection{ISA Emulators and Use Cases}


An {\em instruction set architecture} (ISA) is the abstract interface between a CPU and the software it executes~\cite{isa_definition}.
%
The ISA typically consists of instruction sets and their formats, registers (including supported data types), privilege levels, and trap or error handling mechanisms~(\autoref{tab:riscv-overview}).  
Examples of famous ISAs include x86, RISC-V, and Arm.

An ISA emulator---also referred to as a CPU emulator or processor emulator---is a software tool that enables a computer system to execute programs designed for a different ISA than the one it natively supports.
In terms of RISC-V, the most popular ISA emulators include QEMU~\cite{qemu-system-emulation}, Spike~\cite{spike}, RVVM~\cite{rvvm}, and Renode~\cite{renode}.
ISA emulators are used for OS and firmware development, architecture research, debugging, hardware-software co-design, and validation before hardware is available. In essence, they serve as substitutes for physical hardware when real hardware is expensive, unavailable, or inconvenient for automated testing. 

%


\begin{table}[t]
\centering
\footnotesize
\caption{Brief RISC-V ISA overview for the \cc{RV64gc} CPU.}
\label{tab:riscv-overview}
\resizebox{\columnwidth}{!}{
\begin{tabular}{|p{0.99\linewidth}|}
\hline

\textbf{Privilege Modes}: 
{\em M-mode} for firmware; {\em S/U-mode} for operating system and applications, resp.; 
{\em VS/VU-mode} reserved for guest virtual machines. \\
\hline
\textbf{Instruction Extensions}: 
M (multiply/divide), A (atomic), F (single-precision FP), D (double-precision FP), 
V (vector), C (compressed instructions)\\
\hline
\textbf{General Registers}: 32 integer registers (\texttt{x0}--\texttt{x31}).
32 floating-point registers (\texttt{f0}--\texttt{f31}); 32 vector registers (\texttt{v0}--\texttt{v31}).\\

\hline
\textbf{Control-Status Registers (CSRs)}: 150+ for cpuid (e.g., \cc{mvendorid}), status (e.g., \cc{mstatus}), trap handling~(e.g., \cc{mcause})
and others (e.g., \cc{satp}).\\
\hline
{\bf Trap/Error-Handling}:
Interrupts and exceptions handled in M-mode; Delegation to S/U-modes possible under certain configurations by M-mode.\\ 
\hline
\end{tabular}
}
\end{table}

Real-world usage of RISC-V ISA emulators include QEMU-based firmware development of the OpenTitan chip~\cite{opentitan_qemu}, an open-source security co-processor that acts as a silicon root-of-trust (protecting cryptographic and other secrets).
Similarly, NASA's High Performance Spaceflight Computing (HPSC) processor is a RISC-V CPU-based system-on-chip designed for future space missions. Its software ecosystem leverages QEMU for emulation of HPSC environments, allowing software to be validated before deployment~\cite{nasa_hpsc_faq}. In embedded systems, Zephyr is a real-time operating system (RTOS) for connected and resource-constrained devices, and its \code{qemu\_riscv64} board configuration uses QEMU to emulate the RISC-V architecture and run Zephyr applications~\cite{zephyr_qemu_riscv64}.
\subsection{ISA Conformance Bugs with Example}
\label{s:impact}



\begin{figure}[t]
\centering
\includegraphics[width=\columnwidth]{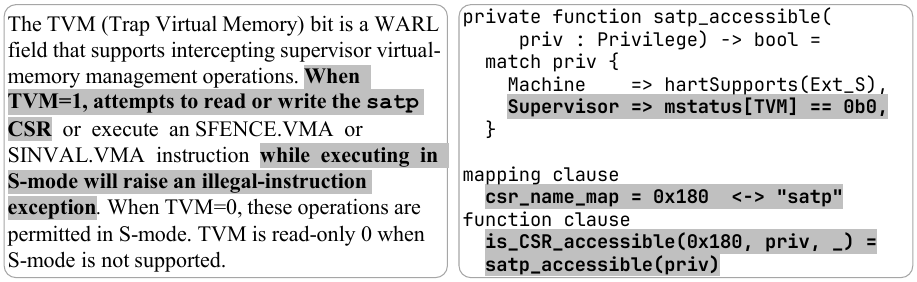}
\caption{Highlighted specification for \cc{satp} register in natural language ISA manuals (left) and RISC-V Sail format (right).}
\label{fig:specification-background}
\end{figure}

Faithfully emulating an ISA is challenging because modern ISAs are large, complex, and continuously evolving. 
For instance, RISC-V supports more than 
\num{1100} instruction variants, 
\num{200} registers, and many hardware extensions, resulting in greater than \num{11000} {\em specification rules}.
%
This specification is mainly described in ad hoc natural language across large hardware manuals~\cite{riscv_isa_manual} 
and only {partially-available} in RISC-V's Sail architectural specification language~(\autoref{fig:specification-background}). 
Moreover, the specification is highly-dependent on aspects such as
instruction semantics, privilege level, 
exception behavior, 
memory state, and interactions with other architectural state (i.e., register). 


%
When an emulator deviates from the ISA specification in an {\em architecturally-visible} manner (i.e., can have an effect on the software), we call it an {\em ISA conformance bug}.
%
Such bugs can be subtle: the emulator may continue running normally, while the incorrect behavior only affects software execution hundreds or even thousands of instructions after the deviation under very specific environment conditions (e.g., register state). 
This makes it highly-challenging to detect ISA conformance bugs during emulator development. Prior work~\cite{amit,examiner,path} has shown that even popular and widely-used x86 and Arm ISA emulators contain many ISA conformance bugs. 
%


\autoref{fig:specification-background} illustrates a RISC-V specification rule related to the \cc{satp} control-status register (CSR), which is used by privileged software to control page tables.
RISC-V allows a configuration state by setting the \cc{TVM} bit in the \cc{mstatus} CSR where \cc{satp} can only be accessed by the highest privilege mode (i.e., \mmode where the firmware executes), instead of by the operating system~(OS) kernel (which executes in \smode).
If this state is active, any access to \cc{satp} from the \smode should raise an illegal instruction exception.
%

%
The aforementioned specification rule is related to an ISA conformance bug previously discovered in QEMU~\cite{oldbug}, where despite setting \cc{TVM}, both read and write operations to the \cc{satp} were allowed in \smode.
This is a major problem because firmware and OS developers, unaware of this requirement, would program their software on the emulator in a way that would result in a crash~(due to an illegal instruction exception) when transferred to the real RISC-V hardware.
For a security chip such as OpenTitan or NASA's HPSC systems that rely on QEMU, this can hide firmware bugs in code that protects boot, or cause failures in hardware testing and mission deployment, and thus pose significant real-world consequences.
Such bugs exist in many aspects of ISA emulation such as vector and floating-point operations that are used for on-device machine learning and atomic instructions used for synchronization~(refer to~\autoref{s:eval:bugs}).
Taken together, these bugs corrupt the contract between ISA specifications and emulator-based infrastructure. A wrong CSR mask, trap cause, or privilege check can become a wrong oracle for operating system code, compiler tests, firmware, or future conformance tests.

\section{Goal and Case Study}
\label{case-study}

Our goal is to {\em design a specification-guided detector for ISA conformance bugs in RISC-V emulators}.
Such a detector must (a) derive precise architectural requirements from the ISA specification and (b) validate emulator behavior against derived specifications.
This section provides a case study leveraging state-of-the-art techniques~(including symbolic execution and agentic workflows) on each step to illustrate challenges.

\subsection{Deriving Accurate and Precise Specifications}
\label{s:derive}

\begin{figure}[t]
\centering
\includegraphics[width=\columnwidth]{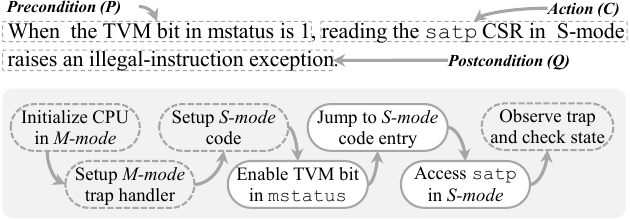}
\caption{Natural language {\em Hoare triple} extracted from \cc{satp} and the test pseudocode required for this rule. The shaded parts in the test denote the environment setup.}
\label{fig:specification-nl-hoare}
\end{figure}

Given that RISC-V ISA specification is provided in both natural language and architectural language, called  {\em Sail} (\autoref{fig:specification-background}), we can try to extract specification rules by leveraging (1) symbolic execution of the Sail representation~\cite{examiner,fastpokeemu,path,tempel} or (2) Large Language Model (LLM) agents to extract rules from the natural representation.
To establish a baseline for evaluation, we selected \totalInstruction instruction and \totalCsr CSR targets (\theName) and manually inspected the entire specification to form {\em ground-truth} rules.
Our rules were formed in the classic {\em Hoare triple} format--{\em \{P\}~C~\{Q\}}--consisting of a precondition state ({\em P}), action state ({\em C}), and postcondition state ({\em Q}).
\autoref{fig:specification-nl-hoare} illustrates an example of a rule formed related to \cc{satp}.
In total, we were able to manually construct \totalRule ground truth rules from the RISC-V specifications~(\cc{RV64gc}).
Starting with the symbolic execution approach, we used the well-known Isla engine~\cite{isla} to symbolically execute the RISC-V Sail implementation of each evaluated instruction and register.
Note that symbolic execution generates path constraints and we mapped each generated path constraint to one of our extracted rules. Moreover, recent work shows that LLMs have symbolic execution capabilities~~\cite{symbolic_for_llm_2,symbolic_for_llm}, and therefore we programmed an LLM agent using GPT-5.6 ({\bf {\em SymAgent}}) to generate symbolic path constraints from the Sail implementation. 

\begin{table}[t]
\centering
\caption{Rule coverage of existing approaches for deriving specification rules. There were \totalRule ground truth~(GT) rules.}
\label{tab:rule_coverage_existing_approaches}
\scriptsize
\setlength{\tabcolsep}{2pt}
\begin{tabularx}{\columnwidth}{@{}c|X|ccc|cc@{}}
\toprule
\textbf{Category} & \textbf{Approach} & \textbf{Recovered} & \textbf{Valid} & \textbf{Missed} & \textbf{Precision} & \textbf{{Recall}} \\
\midrule
\multirow{2}{*}{\shortstack[c]{\textbf{Symbolic}\\\textbf{Execution}}}
& \mbox{Isla~\cite{isla} + Sail}    & 19 & 19 & 69 & 100.0\% & 21.5\% \\
& \mbox{{\em SymAgent} + Sail}      & 77 & 22 & 66 & 28.5\% & 25.0\% \\
\midrule
\multirow{4}{*}{\shortstack[c]{\textbf{Natural}\\\textbf{Language}}}
& \mbox{{\em MemAgent} {(DSv4)}}    & 36 & 11 & 77 & 30.5\% & 12.5\% \\
& \mbox{{\em MemAgent} {(GPT-5.6)}}  & 45 & 19 & 69 & 42.2\% & 21.5\% \\
& \mbox{{\em DocAgent} {(DSv4)}}    & 34 & 23 & 65 & 67.6\% & 26.1\% \\
& \mbox{{\em DocAgent} {(GPT-5.6)}}  & 46 & 25 & 63 & 54.3\% & 28.4\% \\
\bottomrule
\end{tabularx}
    \begin{tablenotes}
        \item[\textbf{1}]
        {\scriptsize {\bf Precision} $\rightarrow$ Valid / Recovered, {\bf Recall ({\em Specification Coverage})} $\rightarrow$ Valid / GT}
    \end{tablenotes}
\end{table}

\autoref{tab:rule_coverage_existing_approaches} (top) shows that, despite non-trivial engineering effort, symbolic execution approaches cover only a fraction~(i.e., 21.5\%) of the \totalRule ground truth rules. 
This is due to two reasons. 
First, our manual inspection of Sail revealed that some rules were entirely missing~(e.g., we only noticed 8 rules related to \cc{satp} in Sail, while the natural language manual contained 13 rules), showing that RISC-V Sail trails the natural language specification.
Second, symbolic execution approach is famous for path explosion. In our experiment on the CSR logic, the system only explored approximately 54\% paths, while crashing from memory limits on the rest. 
{\em SymAgent} helps to overcome these limits, resulting in higher coverage but yet far from ideal in terms of complete specification retrieval.

Next, we evaluated two LLM-agent-based approaches to extract specifications from the natural language ISA manuals.
{\bf {\em MemAgent}} is not provided the manual, but rather is asked to retrieve specifications from pretrained knowledge.
Note that all our instructions and registers predate the training cutoff date for our LLMs.
In contrast, {\bf {\em DocAgent}} was provided the relevant ISA manuals~(converted from PDF into text) and asked to use this as its knowledge base.
%
The agents were asked to directly retrieve rules in the natural language {\em Hoare triple} format~(\autoref{fig:specification-nl-hoare}) using {\em Chain-of-Thought}~\cite{chain}, a well known technique in LLMs. 
Specifically, the agents were initially prompted to get all accurate and complete information about \totalTarget selected architectural targets (i.e., instructions or registers) in plain paragraphs from their knowledge base.
Then, they were prompted to convert the plain paragraphs to {\em Hoare triple} specification rules.

\autoref{tab:rule_coverage_existing_approaches} (bottom) shows that while we do see an increase in recovered rules compared to the pure symbolic execution approach, specification coverage only marginally increases in the best case~(i.e., 28.4\%) because many recovered rules are incorrect~(e.g., provide the wrong postcondition).
Additionally, we see that providing the natural language ISA manual as knowledge base only improves specification coverage marginally for {\em DocAgent}, but significantly improves precision.
%
%
We believe this may be because the manuals are long and complex, and create context-window limitations for agents when they try to inspect them and retrieve rules.
Prior studies also show that LLMs may fail to reliably use relevant information in long prompts or contexts~\cite{lost-in-the-middle}.
Precision is improved likely because the rules are now better grounded in the (correct) knowledge base.

\begin{mybox}
{Retrieving specifications from ISA manuals provides better coverage than Sail, but standard agentic workflows exhibit limited precision and specification coverage}.
\end{mybox}

\subsection{Validating Emulator Behavior Against Specifications}
\label{s:validate}

After deriving specification rules, agentic workflows can validate them by 
(1) programming the agent to inspect emulator codebase for rule conformance or (2) generating test cases for each rule and executing them on the emulator to observe behavior.
We evaluated both approaches using the \totalRule ground truth rules (extracted in previous section) and an older QEMU commit~\cite{qemu_mstatus_tw_tsr_2020}.
In that commit, GitHub comments revealed that the emulator codebase had \bugViolate violated rules (i.e., bugs), which had been discovered by developers and fixed later.

\begin{table}[t]
\centering
\caption{Statistics related to test case generation for \totalRule ground truth specification rules.
}
\label{tab:direct_assembly_tc_qemu_bug_recovery}
\scriptsize
\setlength{\tabcolsep}{1.5pt}
\renewcommand{\arraystretch}{1.05}
\begin{tabularx}{\columnwidth}{@{}c|X|ccc|cc@{}}
\toprule
\textbf{Category} & \textbf{Approach} & \textbf{Correct} & \textbf{Failed} & \textbf{Bugs} & \textbf{Precision} \\
\midrule
\multirow{4}{*}{\shortstack[c]{\textbf{Test}\\\textbf{Generation}}}
& {\em TestAgent} with {\em Zero-Shot} (DSv4)              & 13 & 75 & 2/5 & 14.7\% \\
& {\em TestAgent} with {\em Zero-Shot} (GPT-5.6)           & 21 & 67 & 3/5 & 23.8\% \\
& {\em TestAgent} with {\em Few-Shot} (DSv4)              & 38 & 50 & 2/5 & 43.1\% \\
& {\em TestAgent} with {\em Few-Shot} (GPT-5.6)             & 42 & 46 & 3/5 & 47.7\% \\
\midrule
\multirow{2}{*}{\shortstack[c]{\textbf{Code}\\\textbf{Inspection}}}
& {\em InspectAgent} (DSv4)     & 42 & 46 & 2/5 & 47.7\% \\
& {\em InspectAgent} (GPT-5.6)   & 35 & 53 & 2/5 & 39.7\%\\
\bottomrule
\end{tabularx}

    \begin{tablenotes}
        \item[\textbf{1}]
        {\scriptsize {\bf Precision} $\rightarrow$ Correct / Total, {\bf Recall} and {\bf Precision} are identical in this setup.}
    \end{tablenotes}

\end{table}

Starting with the code inspection approach, we programmed two agents~(termed as {\bf {\em InspectAgent}}) to inspect the codebase of QEMU.
To simplify inspection, we manually retrieved all relevant files that contained code/headers for these instructions and registers and asked the agents to confirm compliance.
\autoref{tab:direct_assembly_tc_qemu_bug_recovery} (bottom) shows that the agents were only able to correctly confirm compliance for {39.7}--{47.7}\% of the rules, and in terms of violated rules were only able to detect 2 out of the \bugViolate bugs.
We believe this is because while LLMs are very good at understanding individual code fragments, they are still imprecise and inaccurate at deciphering complex control- and data-flow relationships across functions, especially in large codebases written in low-level languages~\cite{fm-agent}.
Next, we evaluated test case generation and validation using {\bf {\em TestAgent}}.
Note that each test case for an ISA specification rule is essentially a {\em tiny OS kernel image}~(typically 100-300 instructions) containing executable assembly that performs environment setup (e.g., trap handling and CPU state initialization), action execution, and postcondition oracle check.
\autoref{fig:specification-nl-hoare} (bottom) shows the test case pseudocode for the \cc{satp} rule.
We asked the agent to create these test kernels in two modes: \textbf{{\em Zero-Shot}}, where the agent generates kernel entirely from its memory and \textbf{{\em Few-Shot}}, where we provided the kernel with example code snippets for RISC-V architectural state initialization~(e.g., trap handling, code setup, etc.) from a pre-existing open-source kernel implementation to aid test generation~\cite{xv6}.
The agents were also allowed to compile their generated test cases and repair syntax errors based on compiler feedback.
\autoref{tab:direct_assembly_tc_qemu_bug_recovery} (top) shows that \textbf{{\em Zero-Shot}} agents are only able to correctly generate test cases for {14.7--23.8}\%. \textbf{{\em Few-Shot}} agents improve accuracy (to {43.1--47.7}\%) because they reduce incorrect environment setup initialization, but yet accuracy remains low.
We inspected the remaining incorrect test cases and found that the errors that cause crashes were distributed along all three steps (environment, test, and oracle). 
For instance, sometimes the test case would fail to initialize an architectural register (e.g., \cc{mstatus}) before transitioning privilege modes to \smode, which would result in the test case raising an exception even before the event (action) was executed. 
%
%
This trend follows existing work that shows current language models still trail generation of assembly language code compared to higher-level languages~\cite{wei2026supercoderassemblyprogramsuperoptimization}.

\begin{mybox}
Even if specifications can be retrieved, standard agentic workflows exhibit limited precision in validating emulator behavior both directly and through test cases.
\end{mybox}

\section{\sys}
\label{s:design}



Inspired by our goal and the results of our case study, \sys implements an advanced agentic framework for specification-guided testing of ISA emulators.
The framework retrieves specification rules from natural language manuals~(foregoing reliance on incomplete Sail) and generates test cases to verify emulator behavior on these specifications.
%
Our hypothesis behind \sys's design is that standard agentic workflows currently exhibit low precision and recall because they lack a (1) structured rule retrieval strategy tailored to ISA manuals and produce ad hoc text-based rules that cannot be readily machine-checked or refined and (2) guided test generation process that minimizes error-prone assembly code generation.
This section addresses these problems.

\subsection{Formalized Structured Specification Retrieval}
\label{s:design:specification}

\begin{figure}[t]
\centering
\includegraphics[width=\columnwidth]{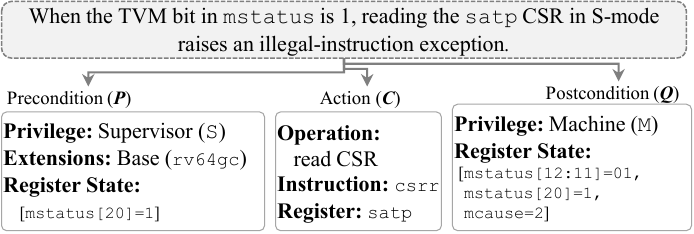}
\caption{Formal specification rule containing precise architectural state derived by \sys in the {\em Hoare triple} format.}
\label{fig:hoare-formal}
\end{figure}

Instead of creating ad hoc specification texts, we propose an approach to create formalized {\em Hoare triple} specification rules,
where preconditions and postconditions ({\em P/Q}) are represented in {\em formal architectural state} of the system.
We define this formal state using three main aspects: (1) the {\em privileged mode} in which the event or instructions need to be executed, (2) the {\em hardware extensions} that must be enabled or disabled on the system, and (3) the {\em register state}~(including both privileged and unprivileged registers) of the system prior to or after an event.
The action~({\em C}) is represented as a set of operations, each of which can be defined by a tiny set of instructions.
\autoref{fig:hoare-formal} describes our formal representation of the \cc{satp} specification rule.
The precondition state describes the system to be in S-mode privilege with the bit 20 of \cc{mstatus} (i.e., \cc{TVM} bit) set to 1.
The action operation is defined as reading the \cc{satp} CSR, which is a single instruction operation involving the \cc{csrr} instruction.
The postcondition models the illegal instruction exception into a register state indicating the system has switched privilege mode to \mmode (\cc{mstatus[12:11]}) and raised an exception of the value \cc{mcause=2}.
As can be inferred, both the preconditions and postconditions provide machine-checkable representations.
%

\begin{figure}[t]
\centering
\includegraphics[width=0.99\columnwidth]{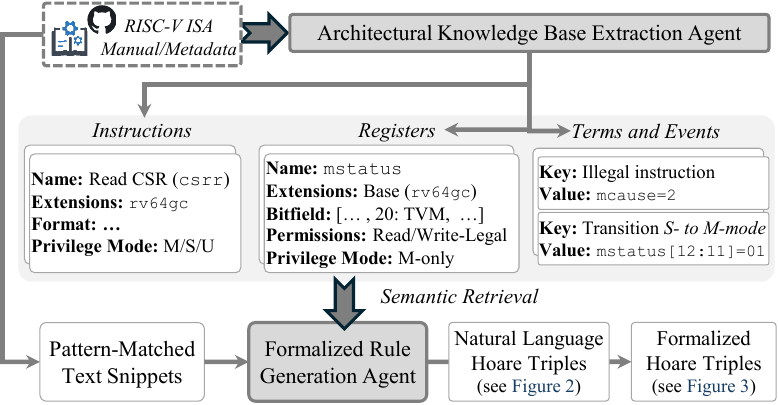}
\caption{Illustration of formalized specification retrieval, including knowledge base extraction and semantic retrieval.}
\label{fig:design-overview}
\end{figure}

%
The rest of this section describes our structured information retrieval methodology to generate and refine specification rules in the aforementioned formal representation~(\autoref{fig:design-overview}).
%



\vspace{0.2em}
\noindent
{\bf Architectural Knowledge Base Extraction.}
%
We observe that a single ISA rule often depends on background information outside the local paragraph that describes the rule. For instance, CSR behavior may depend on privilege mode, instruction legality may depend on extension availability, vector behavior may depend on configuration registers (\code{vtype}, \code{vl}), and floating-point behavior may depend on rounding mode and exception flags. 
Therefore, the first step in the framework is to retrieve such background information.
This step is analogous to providing domain knowledge to an LLM-assisted reasoning system
where such knowledge helps LLMs understand expected system behavior, especially when the relevant documents are long and component-specific~\cite{fm-agent,deeplog}. 

In our context, the domain knowledge is ISA-specific: CSR metadata, instruction formats, privilege rules, and extension summaries.
%
To retrieve this knowledge in a structured manner, the system classifies and collects three classes of information: (1) {\em Instructions}, (2) {\em Registers}, and (3) {\em Terms or Events}.
Each instruction is defined by its privilege modes, formats, and extensions.
Registers are characterized by privilege modes, bitfield map and representation (including legal fields), write permissions, and extensions.
The last class includes keywords describing architectural events and their architectural representation (e.g., "illegal instruction" $\rightarrow$ \cc{mcause} is 2.)
\autoref{fig:design-overview} describes the retrieved information relevant to the \cc{satp} rule.
\sys retrieves the aforementioned base using an extraction agent that is provided with the RISC-V ISA manual.
The agent is restricted to this source {\em only} to avoid hallucination.

Semantics related to different registers (e.g., CSRs, general-purpose) and their fields are critical for our final representation to be correct, but our experiments indicate that these semantics are the hardest to be accurate.
We introduce an additional refinement step for this that includes official RISC-V structured metadata for instructions and registers~\cite{riscv_unified_db, riscv_opcodes}.
Specifically, \sys parses this CSV metadata and extracts provided register semantics such as register address, privilege level, legal field masks, and others.
\sys leverages this information to augment or refine the register knowledge retrieved from the ISA manual, and also instantiates parameterized register rules using deterministic templates.
%
%
%
This step also allows us to exclude registers such as scratch and counter CSRs, where read/write is unstable, implementation-dependent, or semantically unhelpful. 
Finally, any register with incomplete information is dropped to avoid producing incorrect rules.

\vspace{0.2em}
\noindent
{\bf Staged Retrieval-Based Rule Formalization.}
%
This design component represents a multi-stage process to convert the ISA manual text into our desired representation.
The first step of the process is to reduce the search space for the generation of a specification rule and generate natural language rules.
Specifically, instead of providing our generation agent with the entire manual text, we piece-by-piece extract short snippets of the manual's text and augment it with relevant information through simple {\em pattern matching}.
For instance, consider a target such as \cc{mstatus} mentioned in a text snippet, the framework retrieves all specification sections that mention that term and provides it to the agent for rule generation.
We instruct the agent to generate natural language-based {\em Hoare triples}~(e.g., \autoref{fig:specification-nl-hoare}) from the provided relevant information.
Extracted rules may still contain multiple requirements. \sys splits them into atomic rules when possible. For example, a rule that describes both a privilege check and a trap cause can be split into one rule about legality and one rule about the exception.
The final step of the process transforms the natural language specifications to our formal representation by leveraging {\em semantic retrieval} from our knowledge base.
The key insight is to ask the agent to form relationships between the wording of the natural language specification and the extracted domain knowledge.
For instance, in our example, the relationships are that (a) \cc{TVM} refers to the bit 20 of \cc{mstatus}, (b) a transition between \smode to \mmode results in \cc{mstatus[12:11]=01}, and (c) an illegal-instruction exception is represented as \cc{mcause=2}.
We provide {\em few-shot} examples to tune the agent to find such relationships. Otherwise, we rely on the agent's reasoning.
\subsection{Harnessed State-Guided Specification Testing}
\label{s:design:testcase}

Given a formalized specification rule, \sys generates a correct test case for this rule based on two workflows. 
First, instead of asking the agent to generate assembly code for the complete environment setup and oracle test~(refer~\autoref{fig:specification-nl-hoare}), \sys provisions a common execution harness for {\em all} tests from existing codebases.
This reduces the task of the agent to only generating small assembly code snippets that transition between the initial architectural state to the precondition state.
Second, the assembly test generation process is broken down into a set of state transition problems, allowing deterministic checks and repair at each stage of the process.
%




\vspace{0.2em}
\noindent
{\bf Cross-Privilege Harness Initialization.}
%
Harnesses for ISA specification tests have been proposed and designed by prior research~\cite{fastpokeemu,examiner}, but their proposed harnesses operate under the assumption of {\em single} instruction tests executing within the same privilege.
In contrast, our test cases verify complex multi-instruction events across privilege boundaries.
For instance, the \cc{satp} test requires transition between \mmode and \smode as well as instructions to setup the precondition state and action in both modes~(refer~\autoref{fig:specification-nl-hoare}).
Therefore, below we provide the design of \sys's harness, which can be easily derived from existing RISC-V kernel implementations~(\autoref{s:implementation}).
%
%

%


For an architectural design, our testing harness contains code that (1) initializes the CPU and its hardware extensions, while setting up software in different privilege modes, (2) allows arbitrary privilege-mode transitions, defining the legal paths between modes via traps, returns, interrupts, and system (environment) calls and (3) installs a deterministic error-handling and trap-vector framework—initializing exception vectors, stack pointers, handler stubs, and shadow bookkeeping—so that any fault or asynchronous event can be monitored.

\begin{figure}[t]
\centering
\includegraphics[width=\columnwidth]{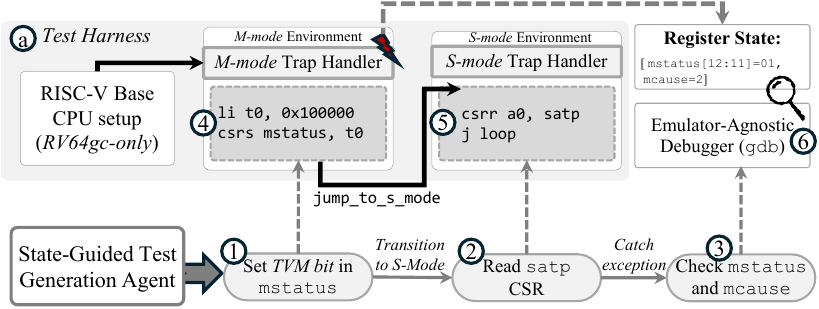}
\caption{Illustration of test harness initialized from existing kernels and state-machine guided test generation for \cc{satp}.}
\label{fig:design-testcase}
\end{figure}

\autoref{fig:design-testcase}~(\WC{a}) provides a simplified illustration of \sys's testing harness for the \cc{satp} rule. 
The harness first initializes the CPU state, without any special extensions since they are not needed for this test. 
Then, it initializes code regions where user-provided instructions can be executed for both \mmode and \smode, while also setting up trap handling in both modes.
%
Next, it predefines interface calls to transition between all available privilege modes and execute user-provided (test case) code at any of these modes.
In these modes, the architectural state is defined to a {\em default} initial state (shown as $P_0$).

As can be inferred from the text above, our harness closely-resembles aspects already implemented in pre-existing kernel implementations.
In fact, our implementation instantiates it from two existing OS kernels, xv6~\cite{xv6} and Linux.
The xv6 harness supports executing test cases related to the baremetal execution modes ({\em M, S, and U-modes}), while the Linux harness additionally supports virtual machine modes ({\em VS and VU-modes}).
We required fewer than 300 lines of C/assembly changes on each kernel to generate these harnesses.
Additionally, both harnesses also provide an emulator-agnostic trapping mechanism using the debugger (\cc{gdb}) that can be invoked at any point during the execution of a test case to inspect the current architectural state (e.g., register values).
%


\vspace{0.2em}
\noindent
{\bf State Transition-Guided Test Generation.}
%
With our common testing harness, the agent's task is to provide assembly code that (a) transitions the system from the initialized architectural state to a rule's precondition state ($P_0 \rightarrow P$) and (b) executes the action event (i.e., {\em C}) being tested within the rule.
This task is divided into planning and generation steps.
In the planning phase, the agent models test case generation as a {\em state machine transition} problem, where {\em nodes} are defined by privilege mode and register state, and {\em edges} define transitionary events.
Based on this plan and an initially learned structure of the harness,
the agent generates assembly code to test the rule.
%

\autoref{fig:design-testcase} illustrates the generated finite state machine for the architectural rule related to \cc{satp}.
During the planning phase~(\WC{1}--\WC{3}), the agent defines how the state should be set in \mmode (i.e., set the TVM bit) to arrive at the precondition~({\em P}), the operation (action) to be performed in \smode, and the oracle result to be checked.
After planning, the agent maps these tasks to the initialized test harness, producing assembly code needed in both \mmode and \smode~(\WC{4}--\WC{5}).
Note that the agent simply calls the existing privilege switch functionality in the harness (i.e., \cc{jump\_to\_s\_mode}).
The agent sets a breakpoint after the action, then prints out and saves the architectural register state.
This state is then deterministically checked (using a Python script) with the oracle result~(\WC{6}).
%
%
%
As can be noted, the overall agentic interactions are significantly simplified, converting a test case comprising $\ge50$ lines (without our harness) to simply 4 lines of assembly code for this rule.
%

One crucial advantage of the planning step is that it {allows the testing framework to {\em iteratively inspect and ensure the correctness of the precondition state} at each step of the state machine transition}.
For instance, at state~\WC{1}, the system inspects the \cc{mstatus} register at bit 20 (i.e., TVM) to ensure it has been correctly set-up before moving to the next step.
Similarly, before state~\WC{2}, the system inspects the register state to ensure it matches the precondition before executing the event.
This allows the framework to quickly inspect and repair test cases if needed.
The repair agent receives the error and minimally revises the test while preserving the original target behavior.
%
%


We also find that the agent often makes small but consequential mistakes in assembly syntax~(e.g., register names) and arithmetic or vector operations~(e.g., result).
To address the first problem, \sys feeds the extracted knowledge base~(\autoref{s:design:specification}) for a specific register to the agent during test generation.
For the second problem, we design a simple arithmetic and vector operation calculator that the agent uses to repair any mathematical errors in the code generation process.
%
{Additionally, when test cases fail to compile or incorrectly set up a rule's precondition or action, \sys can feed error reports back to a repair agent. We allow up to five repair attempts before stopping the agent.}

\vspace{0.2em}
\noindent
{\bf Output Filtration and Reporting.}
%
After repair, \sys executes the test on target emulators. 
If the test case reports a failure condition, which indicates the observed behavior violates the specification-derived oracle, \sys refers to a {\em filtration agent}.
This agent inspects the specification rule, background knowledge, generated test case, and the output to decide whether this is a {\em true bug} or some other error in the process.
%
%
This step helps the analyst rule out failures caused by unsupported functionality, inactive extensions, harness limitations, or an invalid oracle.
The final report contains the target entity, the extracted rule, the test case, the expected result, observed emulator behavior, and execution logs.




\section{Implementation}
\label{s:implementation}

Following our design~(\autoref{s:design}), we implemented \sys as a Python-based pipeline.
The core implementation contains \num{16592} source lines of code (SLoC), counted over the Python source files that implement the end-to-end pipeline, including emulator execution and log analysis for different emulator backends.
%
%
Our implementation currently supports four ISA emulators, namely QEMU~\cite{qemu}, Spike~\cite{spike}, RVVM~\cite{rvvm}, and Renode~\cite{renode}.
Each backend compiles or loads a generated assembly test, executes it under the target emulator, collects architectural outputs, and converts emulator-specific output into a common log format. This common format allows \sys to compare observed behavior against the specification-derived oracle across all supported emulators. 
The implementation is model-independent and supports the OpenAI API: any LLM backend only needs to consume the fixed prompts and return rules, tests, or repairs in the expected format.
%
%
%

\section{Evaluation}
\label{s:evaluation}

Our evaluation answers the following research questions.

\begin{itemize}[leftmargin=*]
\item Can \sys retrieve RISC-V ISA specification rules with high coverage and precision?~(\autoref{s:eval:specification})
\item Can \sys generate {correct} test cases to validate emulator behavior on retrieved specifications?~(\autoref{s:eval:testcase})
\item Can \sys find new validated ISA conformance bugs in modern emulators?~(\autoref{s:eval:bugs})
\item What is the monetary cost of using \sys compared to existing solutions?~(\autoref{s:eval:cost})
\end{itemize}

\PP{Experimental Setup}
We evaluated \sys with three emulators, namely QEMU~(v10.2.50~\cite{qemu_version}), RVVM~(v0.7~\cite{rvvm_version}), and Renode~(v1.16~\cite{renode_version}).
We use RV64GC as the baseline ISA configuration and enable the Vector (V) and Hypervisor (H) extensions when supported by the target emulator.
%

%
The default model for \sys is gpt-oss-120b (GPT-OSS).
We chose this because \sys's agentic workflow simplifies the reasoning task for LLMs, and our initial results indicated performance comparable to that of larger models, while being the most cost-effective solution.
Nevertheless, \sys was also configured to operate using Gemma 4-31b (GEMMA-4), GPT‑5.6 Sol (GPT-5.6), and DeepSeek-V4.1-Flash-1017 (DSv4) to show performance on different model capabilities. We used the default temperature settings for each of these models.
For comparison, we leveraged the most powerful agentic systems we designed in~\autoref{case-study}, namely {\em DocAgent} and {\em TestAgent}.
We used GPT-5.6 with each agent (default temperatures) to compare against best-possible results.
Recall that the agentic systems performed better than symbolic execution~(used by prior work~\cite{examiner,path,tempel}) in specification retrieval tasks.

\subsection{Specification Derivation Precision and Coverage}
\label{s:eval:specification}

In total, \sys (using {GPT-OSS}) was able to retrieve 
{\totalRuleEverything} 
specification rules from the evaluated RISC-V ISA manuals (comprising of \totalCsrEverything registers and \totalInstructionEverything instructions).
The breakdown based on privilege mode was {34.0\%} (M-mode), {13.5\%} (S-mode), {47.3\%} (U-mode), {4.2\%} (VS-mode), and {1.0\%} (VU-mode).
%
%
Note that VS and VU mode rules account for a smaller percentage because they overlap with many rules in S and U modes, respectively.
Moreover, {89.1\%} of these rules were extracted from the base RISC-V specification, while {10.9\%} were from the Hypervisor and Vector extensions.
%


{
In terms of architectural diversity,
\sys's generated rules covered \totalInstructionEverything{} of 1,337 instructions (87.7\%) and \totalCsrEverything{} of 321 registers (75.1\%). 
Examining rule coverage over different ISA extensions, we found that 675 rules were from base integer (I), 106 from multiply/atomic (M/A), 609 from floating-point (F/D/Q), 2,052 from vector (V), 687 from compressed (C), 750 from bit manipulation (B), 354 from cryptography, 4,400 from the supervisor (S) extension, 980 from hypervisor (H), and 1,263 from other extensions.
%
The substantial number of rules extracted from the vector, supervisor, and hypervisor extensions shows that \sys captures architectural requirements from complex ISA extensions.
}

To ascertain precision and recall, we sampled and manually inspected \sys-generated rules against the same ground truth rules used in our case study~(\autoref{case-study}). Recall that these were \totalRule rules from \totalTarget architectural targets (i.e., \theName). 
During inspection, we verified two properties: (1) whether the rule is supported by the cited ISA specification text and (2) whether it preserves the intended architectural meaning.
We define it a hallucination when the system generates rules with incorrect pre-condition, action, or post-condition or omits a rule from the provided text. 
Additionally, we ran an ablation study where we selectively disabled each design element of \sys's retrieval component~(\autoref{s:design:specification}) to observe impact on precision and recall of the generated rules.
\autoref{tab:ablation-for-ground} shows that, in the default GPT-OSS mode, \sys can retrieve 94.3\% of the ground truth with 91.1\% precision---{\bf 3.3$\times$ and 1.7$\times$ higher recall and precision than {\em DocAgent}}~(\autoref{tab:rule_coverage_existing_approaches}).
Moreover, for this ruleset, we observe that \sys's recall degrades gracefully even on weaker models (93.2\% recall even with GEMMA-4), but precision degrades significantly on non-GPT models.
We believe this may be a combination of GPT's better structured reasoning capabilities and our prompts being tested initially on GPT-based models.
%
%
%
The ablation study further shows that each component contributes in improving precision and recall.

For a broader study, we evaluated an expanded ruleset of \totalTargetExpandedValidation architectural targets by adding 3 complex instructions~(\cc{CSRRWI}, \cc{VLE32FF.V}, \cc{FCVT.W.D}) and 2 privileged registers~(\cc{mseccfg} and \cc{mstatus}), with total \totalRuleExpandedValidation rules.
\autoref{tab:ablation-for-ground} shows that \sys maintains generally strong performance on the expanded set, but shows that stronger models help improve recall. 
GPT-OSS remains the sweet spot.
These results also highlight the importance of domain-specific engineering beyond the high-level LLM workflow. In particular, removing staged retrieval-based rule formalization substantially reduces GPT-OSS recall and GPT-5.6 precision.

\begin{table}[t]
\centering
\caption{Ablation study on specification rule generation.}
\label{tab:ablation-for-ground}
\scriptsize
\setlength{\tabcolsep}{2pt}
\renewcommand{\arraystretch}{1.05}
\begin{tabularx}{\columnwidth}{@{}X|cc|cc|cc|cc@{}}
\toprule
\multirow{2}{*}{\raisebox{-1.0ex}{\textbf{Setting}}}
& \multicolumn{2}{c|}{\textbf{GEMMA-4}}
& \multicolumn{2}{c|}{\textbf{GPT-OSS}}
& \multicolumn{2}{c|}{\textbf{DSv4}}
& \multicolumn{2}{c@{}}{\textbf{GPT-5.6}} \\
\cmidrule(lr){2-3}
\cmidrule(lr){4-5}
\cmidrule(lr){6-7}
\cmidrule(l){8-9}
& \textbf{Prec.} & \textbf{Recall}
& \textbf{Prec.} & \textbf{Recall}
& \textbf{Prec.} & \textbf{Recall}
& \textbf{Prec.} & \textbf{Recall} \\
\midrule
\multicolumn{9}{l}{\textit{Base validation set (88 rules)}} \\
\textbf{\sys}
& \textbf{53.2\%} & \textbf{93.2\%} 
& \textbf{91.1\%} & \textbf{94.3\%} 
& \textbf{61.9\%} & \textbf{94.3\%} 
& \textbf{87.4\%} & \textbf{98.9\%} \\ 

\textbf{\sys} (-B)
& 31.8\% & 57.9\% 
& 32.8\% & 55.7\% 
& 41.1\% & 47.7\% 
& 46.5\% & 61.4\% \\ 

\textbf{\sys} (-R)
& 51.5\% & 37.5\% 
& 37.7\% & 38.6\% 
& 69.0\% & 55.7\% 
& 33.5\% & 60.7\% \\ 





\midrule
\multicolumn{9}{l}{\textit{Expanded validation set (\totalRuleExpandedValidation rules)}} \\
\textbf{\sys}
& 76.9\% & 62.0\% 
& 77.0\% & 73.0\% 
& 82.3\% & 81.1\% 
& 79.2\% & 87.7\% \\ 

\textbf{\sys} (-B)
& 75.7\% & 49.5\% 
& 71.4\% & 66.2\% 
& 86.9\% & 65.2\% 
& 87.9\% & 74.5\% \\ 

\textbf{\sys} (-R)
& 64.3\% & 45.8\% 
& 62.0\% & 57.1\% 
& 73.0\% & 68.1\% 
& 39.8\% & 50.7\% \\ 


\bottomrule
\end{tabularx}

\begin{tablenotes}
\item[\textbf{1}]
{\scriptsize
{\bf B} $\rightarrow$ Architectural Knowledge Base Extraction\\
{\bf R} $\rightarrow$ Staged Retrieval-Based Rule Formalization
}

\item[\textbf{1}]
{\scriptsize {\bf Precision} $\rightarrow$ Valid / Recovered, {\bf Recall ({\em Specification Coverage})} $\rightarrow$ Valid / GT}
\end{tablenotes}



\end{table}






{Finally, we examined the impact of model size wihin the same family on specification extraction by evaluating GEMMA-4 E2B, 12B, and 31B using identical prompts, framework components, and ground-truth rules.
\sys achieved precision of 43.5\%, 48.5\%, and 76.9\%, and recall of 43.4\%, 35.8\%, and 62.0\%, respectively.
In comparison, {\em DocAgent} achieved precision of 16.7\%, 31.0\%, and 49.7\%, and recall of 22.3\%, 28.4\%, and 38.0\%, respectively.
These results show that both approaches scale with model size, with \sys achieving greater improvements in precision and recall.
Moreover, \sys consistently outperforms {\em DocAgent} across all three model sizes, indicating that its approach remains effective across different model capacities.}


\subsection{Behavior Validation Using Generated Test Cases}
\label{s:eval:testcase}

Using the derived specifications, we used \sys's test generation framework~(\autoref{s:design:testcase}) to generate test cases for each of our evaluated emulators.
Recall that emulators rarely implement all extensions and architectural targets in RISC-V~(e.g., RVVM does not support the hypervisor extensions) and our framework automatically tests each emulator for implemented hardware extensions.
Therefore, the system ignored rules for unimplemented extensions and produced \totalQemuEverything, \totalRvvmEverything, and \totalRenodeEverything tests for QEMU, RVVM, and Renode, respectively. 
For this task, we wanted to ascertain the correctness rate---{\em how many test cases correctly validate the specification rule?}
Here, we define it an incorrect (or hallucinated) instance when the generator creates a test case that (1) fails to compile/run or (2) incorrectly sets-up the pre-condition/action for a rule. 
The former is detected during compilation and virtual machine boot; the latter using \sys's gdb-based register state-check~(\autoref{s:design:testcase}).
For compilation errors, \sys provides the error report back to the generator and asks it to fix the test case.
%
{Across the \totalQemuEverything QEMU test cases, fewer than 1\% initially failed to compile before repair. After applying iterative repair, all test cases compiled successfully. 
}


We manually inspected the test cases generated for the \totalRule ground truth rules~(i.e., same as \autoref{tab:ablation-for-ground}) to ascertain correctness in terms of the specification rule.
\autoref{tab:ablation} shows that, in the default GPT-OSS mode, \sys can correctly generate test cases for 84.1\% of the rules---{\bf 1.8$\times$ higher recall and precision than {\em TestAgent}}~(\autoref{tab:direct_assembly_tc_qemu_bug_recovery}).
%
The two most common scenarios in which the tests were incorrect was when the agent generated an incorrect instruction format (that would still compile) or get confused about what bit to set within a privileged register.
We also notice marked improvement in test generation using a more powerful model~(e.g., GPT-5.6 and DSv4 reach 96.6\% and 90.9\% precision, respectively).
%
This is likely because recent powerful models are being increasingly optimized for agentic coding and code generation tasks.
%



We also ran an ablation study where we selectively disabled each design element of \sys's test generation component~(\autoref{s:design:testcase}) to observe impact on precision and recall of the generated test cases.
The study shows that each component improves test case correctness.
We noticed an interesting pattern in these results, while removing each design component reduces precision, it does not degrade performance significantly in most settings (except for GEMMA-4), even though removing both components (i.e., becomes {\em TestAgent}) degrades performance considerably. The impact of removing individual components varies across models, with larger reductions observed for weaker models.
Our hypothesis is that, when we only provide the test harness, the agent automatically plans test generation according to the harness.
In the inverse case, the environment setup is also planned by the agent better, resulting in higher-fidelity test cases.
Nevertheless, further investigation is required on this behavior.
%

Additionally, as discussed in~\autoref{s:eval:specification}, we expanded the validation set to \totalTargetExpandedValidation architectural targets, comprising \totalRuleExpandedValidation rules. The results on~\autoref{tab:ablation} show that \sys maintains high test case correctness, with both components consistently improving correctness across all evaluated models.
%

%
{We also evaluated the sensitivity of test case generation to few-shot example selection.
As discussed in~\autoref{s:design:specification}, \sys formalizes architectural relationships between specification rules and register states.
To assess sensitivity to example selection, we evaluated three alternative sets covering the same categories.
Across the four sets, GPT-OSS achieved precision of 89.5\%--95.4\%, while GEMMA-4 achieved precision of 87.2\%--91.0\%.
These results indicate that few-shot example selection has a moderate impact on downstream test case generation, with precision varying by 5.9 and 3.8 percentage points for GPT-OSS and GEMMA-4, respectively.
%
}

\begin{table}[t]
\centering
\caption{Ablation study on assembly test case generation.}
\label{tab:ablation}
\scriptsize
\setlength{\tabcolsep}{3pt}
\renewcommand{\arraystretch}{1.05}
\begin{tabularx}{\columnwidth}{@{}X|cccc@{}}
\toprule
\textbf{Setting}
& \textbf{GEMMA-4}
& \textbf{GPT-OSS}
& \textbf{DSv4}
& \textbf{GPT-5.6} \\
\midrule
\multicolumn{5}{l}{\textit{Base validation set (88 rules)}} \\
\textbf{\sys}
& \textbf{78.4}\% 
& \textbf{84.1}\% 
& \textbf{90.9}\% 
& \textbf{96.6}\% \\ 

\textbf{\sys} (-Cross-Privilege Harness)
& 54.5\% 
& 72.7\% 
& 87.5\% 
& 85.2\% \\ 

\textbf{\sys} (-State-Planned Generation)
& 56.8\% 
& 73.9\% 
& 89.8\% 
& 95.5\% \\ 





\midrule
\multicolumn{5}{l}{\textit{Expanded validation set (\totalRuleExpandedValidation rules)}} \\
\textbf{\sys}
& 89.5\% & 95.4\% & 98.9\% & 98.9\% \\

\textbf{\sys} (-Cross-Privilege Harness)
& 24.2\% & 28.8\% & 53.7\% & 32.3\% \\

\textbf{\sys} (-State-Planned Generation)
& 50.2\% & 41.9\% & 57.5\% & 74.0\% \\


\bottomrule
\end{tabularx}
\begin{tablenotes}
\item[\textbf{1}]
{\scriptsize
{\bf Recall} and {\bf Precision} are identical in this setup.
}
\end{tablenotes}
\end{table}




{Finally, we examined how model size within the same family affects test case generation by evaluating GEMMA-4 E2B, 12B, and 31B under identical experimental settings.
\sys achieved test case correctness of 36.6\%, 81.6\%, and 89.5\%, compared to 33.6\%, 10.6\%, and 58.5\% for {\em TestAgent}, respectively.
These results show that test case correctness consistently improves with model size for \sys, while {\em TestAgent} exhibits inconsistent performance.
}

\subsection{Bug Discovery Effectiveness}
\label{s:eval:bugs}
\label{s:new}

We ran all generated test cases (\sys-GPT-OSS) on our emulator backends to discover new ISA conformance bugs.
Recall that \sys can produce few imprecise rules and test cases~(previous sections).
To automatically prune out these false positives, we pass the output of each test case~(alongside other details such as the test case and specification rule) to the {\em filtration agent} described in~\autoref{s:design:testcase}.
This agent produces compact results and bug reports.
Hallucination, at this stage, is a report from the filtration agent that incorrectly identifies a failing test case as a bug.
We manually inspected the specification text, assembly test, expected result, and emulator log to rule out harness errors, unsupported extensions, inactive extensions, invalid setup, and incorrect oracles.
In total, after filtration, \sys created {48} bug reports, out of which we confirmed \bugNew to be {\em true} ISA conformance bugs (i.e., {8.3\%} false bug report rate post-filtration).
The \bugNew bugs consist of \bugNewQemu in QEMU, \bugNewRvvm in RVVM, and \bugNewRenode in Renode.
We reported each bug to the developers of these emulators and provided patches to address these bugs.
Patches related to 40 of these bugs have been upstreamed, while the remaining 4 are under-review.
For the under-review patches, we are actively working with the developers to make our patches compliant with requirements.
Note that 2 of our reported bugs were also concurrently reported by another developer (around 1.5 weeks before we made our report on GitHub).

\autoref{tab:new-bugs} categorizes each bug found by \sys. 
The bugs span several architectural categories, including vector CSR state, privileged CSR behavior, counter access control, trap delegation, memory-management fences, floating-point instruction semantics, and CSR read/write instructions. This diversity suggests that \sys 
exposes a broader class of specification mismatches across emulator implementations.
We briefly describe two bugs and their impact below:

\begin{table}[t]
\centering
\caption{ISA conformance bugs found by \sys.}
\label{tab:new-bugs}
\scriptsize
\setlength{\tabcolsep}{2pt}
\renewcommand{\arraystretch}{1.06}
\begin{tabularx}{\columnwidth}{@{}>{\centering\arraybackslash}p{0.2\columnwidth}|c|X@{}}
\toprule
\textbf{Category} & \textbf{Total} 
& \textbf{Brief Description of Reported Bugs} \\
\midrule

\textbf{Vector Ops.} {(M/U-mode)}
& \textbf{11}
& Incorrect masking, CSR aliasing, saturation state, restart values, vector state tracking, and fault handling at first load. \\
\midrule

\textbf{Privilege State Semantic} {({\em all}-modes)}
& \textbf{13}
& Wrong traps, permissions, delegation bits, CSR read side effects, and incorrect illegal-instruction versus virtual-instruction exceptions in virtual user mode. \\
\midrule

\textbf{CSR Fields} {(M/S-mode)}
& \textbf{8}
& Exposed reserved modes, preserved unsupported bits, and missing low bit masking for exception PC CSRs. \\
\midrule

\textbf{FP Semantics} {(U-mode)}
& \textbf{3}
& \cc{FMSUB.S}, \cc{FCVT.D.L}, \cc{FCVT.W.S}: incorrect invalid flag behavior, ignored rounding modes, and missing inexact flags. \\
\midrule

\textbf{Trap State} {(M/S-mode)}
& \textbf{2}
& \cc{MRET}, \cc{SRET}: missing updates to interrupt enable stack bits such as \cc{MPIE} and \cc{SPIE}. \\
\midrule

\textbf{System Counters} {(M-mode)}
& \textbf{2}
& \cc{seed}: missing illegal instruction behavior for entropy CSR access and counters advancing despite inhibition. \\
\midrule

\textbf{Atomic Inst.}~{(U-mode)}
& \textbf{1}
& \cc{SC.W}: misaligned store conditional can complete without raising the required address misaligned or access fault exception. \\
\midrule

\textbf{Integer Bit-Manipulation} {(U-mode)}
& \textbf{4}
& \cc{PACK}, \cc{PACKH}, \cc{PACKW}: incorrect packed integer results, missing \cc{rs2} contribution, zero result for \cc{PACKH}, and missing RV64 sign extension for \cc{PACKW}. \\
\midrule
\textbf{Total} & \textbf{\bugNew} & \textbf{QEMU (\bugNewQemu bugs), RVVM (\bugNewRvvm bugs), and Renode (\bugNewRenode bugs).} \\
\bottomrule

\end{tabularx}
\end{table}

\begin{packeditemize}
    \item {\em Unstable interrupt state handling:}
    %
    RISC-V CPUs depend on context switch instructions (\cc{mret} and \cc{sret}) to automatically re-enable interrupts~(through PIE bit in the status registers) after an exception.
    We found two bugs in RVVM where both instructions would leave interrupts disabled, resulting in a scenario where later trap/return sequences would cause scheduler and timer interrupts to be incorrectly delivered.
    Safety-critical systems depend on timely interrupt delivery and firmware prototyped using a non-conformant emulator can result in real-world safety violations.
    %

    

    \item {\em Privileged instruction/register access}: Apart from software-hardware prototyping tasks~(described in~\autoref{s:background}), emulators are also used for malware analysis under controlled settings~\cite{malware-analysis1,malware-analysis2,malware-analysis3}.
    However, we find that malware may change their behavior if they can detect they are being emulated~\cite{examiner}.
    We found two such detection oracles in {Renode and RVVM}, where the privileged \cc{sfence.vma} instruction and \cc{seed} register were accessible from \umode without an illegal instruction exception.
    A malware could have easily used these oracles to determine they are being emulated.
    %
    

\end{packeditemize}



The next question we wanted to answer is---{\em how many of \sys discovered bugs would have been detected by a baseline agentic workflow?} 
Recall that bug detection requires the baseline workflow to both (a) generate the specification rule related to the bug and (b) design a test case that validates the specification rule and confirms the bug. 

To answer the aforementioned question, we leveraged 
{\em DocAgent} and {\em TestAgent}.
%
%
Note that for these experiments, we disabled web search, since we had already reported these bugs and did not want to taint the results. 
To generate specification rules, we tasked {\em DocAgent} with retrieving specifications for the architectural targets associated with the \bugNew confirmed bugs~(\autoref{tab:new-bugs}).
%
Then, we manually checked which ones correspond to the specification rule for triggering the new bugs.
For each of these specification rules, we then instructed the {\em TestAgent} (using Few-shot examples of kernel binaries) to generate test cases, and attempt to trigger the bugs.

Our experiment indicated that {\em DocAgent} generated 913 total rules, and covered 39 rules that can generate the new bugs~(i.e., 39/43 specification coverage). Note that the total bug count is \bugNew bugs, but one of these bugs is the same for 2 emulators (\cc{vxrm} for QEMU and Renode). Out of these 39 specification rules, {\em TestAgent} (few shot GPT-5.6) can only trigger the bug effectively with the test case for only 17 new bugs. Hence, the baseline approach achieves only 39.5\% (17/43) effectiveness in terms of bug discovery.
Consequently, these results indicate that \sys is {\bf 2.5$\times$ more effective than baseline agentic approaches at bug discovery}, despite using a weaker language model~(i.e., GPT-OSS vs GPT-5.6).
%
Simply using a stronger model is not sufficient. 
The baseline agent receives useful information, but it must still connect specification rules to emulator behavior, construct a trigger, and compute a correct oracle; all tasks that \sys significantly improves on.

%
Finally, for further validation, we also asked the question---{\em is \sys able to detect previous historical ISA conformance bugs?}
We evaluate historical bug recovery using \bugOldEverything previously known QEMU ISA conformance bugs. These bugs are taken from public QEMU commits and cover CSR permissions, WARL behavior, privilege checks, trap behavior, and address-translation CSRs. These bugs can be seen in QEMU GitHub repo~\cite{qemu_github_repo} between 2020 and 2024. 
Our experiment showed that \sys (with GPT-OSS) was able to detect all the \bugOldEverything old bugs in QEMU.

\subsection{Cost Realism and Comparison}
\label{s:eval:cost}

The cost analysis asks whether the additional components and tasks in \sys make it more expensive than baseline agentic workflows with stronger models.
We compare the cost of \sys against both {\em DocAgent} and {\em TestAgent} using a pricing snapshot from OpenRouter~\cite{openrouter} for generating and validating our ground truth \totalRule rules~(\autoref{case-study}) against QEMU. Token-based pricing is commonly used for LLM cost reporting~\cite{cost_llm}.
\autoref{tab:cost} shows that \sys is still {\bf orders of magnitude cheaper than using baseline workflows}.
The baselines use the powerful GPT-5.6 with curated specification excerpts and source-code snippets. In contrast, \sys uses more total tokens because it decomposes the task into rule extraction, rule enrichment, test generation, repair, and execution-guided refinement. 
However, this decomposition allows \sys to run effectively on lower-cost models, while still achieving significantly better bug detection and cost-effectiveness. 


\begin{table}[t]
\centering
\caption{Token and cost comparison.}
\label{tab:cost}
\scriptsize
\setlength{\tabcolsep}{2pt}
\renewcommand{\arraystretch}{1.05}
\begin{tabularx}{\columnwidth}{@{}X|cc|ccc@{}}
\toprule
\textbf{Approach} & \textbf{IT} & \textbf{OT} & \textbf{I\$} & \textbf{O\$}& \textbf{\$} \\
\midrule
\mbox{{\em DocAgent} {(GPT-5.6)}} &  \num{10350} &  \num{1775} & \$5.0 & \$30.0 & \$0.105 \\
\mbox{{\em TestAgent with Few-Shot} {(GPT-5.6)}} & \num{142114} &  \num{59210} & \$5.0 & \$30.0 & \$2.487 \\
\midrule
\textbf{\sys} {\em for Spec Retrieval} (GPT-OSS) &  \num{257202} &  \num{26172} & \$0.039 & \$0.18 & \textbf{\$0.015} \\
\textbf{\sys} {\em for Spec Testing} (GPT-OSS) &  \num{327625} &  \num{5028} & \$0.039 & \$0.18 & \textbf{\$0.014} \\
\bottomrule
\end{tabularx}
\begin{tablenotes}
\item[\textbf{1}]
{\footnotesize
{\bf IT} $\rightarrow$ "Input Tokens",
{\bf OT} $\rightarrow$ "Output Tokens",
{\bf I\$} $\rightarrow$ "Cost per Million Input Tokens",
{\bf O\$} $\rightarrow$ "Cost per Million Output Tokens", and
{\bf \$} $\rightarrow$ "Total Cost".
}
\end{tablenotes}
\end{table}

\section{Threats to Validity}

We actively mitigated three potential internal threats to our study. 
First, like any system that relies on LLMs, outputs may be inconsistent or simply incorrect. 
We reduce inconsistency risk using fixed prompts, fixed model settings, and deterministic repair mechanisms.
We reduce incorrectness by using official RISC-V ISA manuals and structured  metadata~\cite{riscv_opcodes, riscv_unified_db}, instead of relying on the LLM's memory when generating specification rules. 
Second, to minimize the possibility of false positives, we validated each bug detected by our system. Rather than relying solely on manual code inspection, we constructed a test case for every reported bug and carefully verified its behavior.
We also reported the bugs to the corresponding project maintainers; many have since been independently confirmed and fixed, providing additional evidence that our reported bugs are genuine.
Third, we also minimized human error and bias during the analysis of our results (e.g., specification coverage, precision, and test accuracy) as well as comparison to baseline agentic workflows.
Specifically, multiple authors~(refer next section) discussed these results and resolved potential disagreements through discussion.
For instance, this helped uncover an initial incorrect methodology where {\em DocAgent} (with GPT-5.6) was generating correct specification rules~(\autoref{tab:rule_coverage_existing_approaches}), but the rules were mislabeled in the analysis.

We also took steps to ensure generalizability of our results.
We evaluated three distinct emulator codebases (i.e., QEMU, RVVM, and Renode) and found bugs in all these systems.
For these emulators, we evaluated several diverse RISC-V targets such as privileged state, vector state, counters, floating-point behavior, and CSR behavior.
Finally, our work only focuses on RISC-V, but the system can
%
can be adopted in other architectures with ISA-specific adaptations~(refer to~\autoref{s:discussion}).
%


\section{Discussion on Human Validation Effort}

\sys only requires users to verify if the generated outputs (i.e., post-filtration candidate bugs) are true bugs.
In our workflow, the automatically-generated and filtered 48 results were inspected by two human reviewers: with 1.5 years and 6 years of RISC-V experience, respectively. 
We took the following steps. 
One reviewer initially examined the output (including agent rationale) and traced the report back to the manual specification. 
If correct, the same reviewer examined the test to determine if it matched the specified rule. 
Then, both the reviewers met to examine the results, make a final call, and report it to the maintainers. 
%
%
Validation took approximately 10-30 minutes for each bug report.

\section{Limitations and Future Work}
\label{s:discussion}


Our approach relies on natural language manuals to retrieve ISA specifications.
Consequently, its effectiveness depends on the correctness and completeness of these manuals. If a manual contains inaccurate, ambiguous, or outdated documentation, our approach may infer incorrect or incomplete specifications, potentially leading to missed bugs or false positives. While high-quality documentation is common for ISAs, this dependency remains an inherent limitation of our technique.




Future work can extend our framework to emulators of other (non-RISC-V) ISAs with one-time engineering efforts.
%
OculusISA's specification rule extraction component~(\autoref{s:design:specification}) is architecture-agnostic and only requires effort in our implementation to change RISC-V knowledge sources to their x86/Arm counterparts. 
The test generation component~(\autoref{s:design:testcase}) would require designing an architecture-specific harness, but as we show, such harnesses can be trivially adapted from existing kernels. The remaining effort would simply be to plug in the corresponding x86/Arm compiler and emulator backends. 
Finally, physical CPUs also sometimes contain ISA specification bugs (also called {\em errata}~\cite{intel_sdm}).
The same specifications that \sys generates can be leveraged to test physical CPUs. However, this would require a more complicated debugging and test harness setup, which we leave to future work.

\section{Related Work}
\label{s:related_work}

Several works have been proposed for ISA conformance testing on x86 and Arm architectures.
EmuFuzzer~\cite{emufuzzer} and KEmuFuzzer~\cite{kemufuzzer} leverage random seeds and manually-written instruction templates to fuzz the x86 unprivileged and privileged ISA specification, respectively, but it is challenging to cover a wide-range of specification using random seeds.
PokeEMU~\cite{path} (and its successor Fast-PokeEmu~\cite{fastpokeemu}) improve specification coverage by symbolic execution of a high-fidelity emulator~(e.g., x86 Bochs) and use it to test low-fidelity emulators.
In practice, perceived high-fidelity emulators do not cover the entire specification or may be proprietary~\cite{amit}.
Recent work has introduced Examiner~\cite{examiner} and Examiner-Pro~\cite{examiner-pro} that leverage symbolic execution over the Arm architectural language, but our experiments~(\autoref{case-study}) show that such languages may not specify the complete ISA, and run into path exploration limitations of symbolic execution engines.

Distinct from ISA testing, recent work uses LLMs to automate test oracles and generate unit tests for application software~\cite{
llm_assert_78,llm_assert_84,llm_assert_77,llm_assert_18,llm_assert_55,
llm_assert_66,llm_assert_63,llm_assert_70,llm_assert_45,
llm_assert_17,llm_assert_53,llm_assert_31,
llm_assert_16,llm_assert_40,llm_assert_30,llm_assert_59,llm_assert_91,
llm_assert_57,llm_assert_94,llm_assert_81,llm_assert_74,llm_assert_64,
llm_assert_62,llm_assert_54,llm_assert_96,llm_assert_28}.
Other LLM based oracle work targets metamorphic relations~\cite{
llm_mr_47,llm_mr_95,llm_mr_71,llm_mr_89}, likely invariants~\cite{
llm_inv_19,llm_inv_61,llm_inv_88}, and exceptional behavior tests~\cite{llm_exception_93}.
LLM-based invariant extraction is the closest line of prior work to \sys because it treats oracles as conditions that must hold over valid executions. Prior studies have used LLMs to generate postconditions from natural language intent and method implementations~\cite{llm_inv_19}, infer preconditions and postconditions from comments or documentation~\cite{llm_inv_88}, and produce Daikon-like likely invariants such as class invariants, preconditions, postconditions, and loop invariants~\cite{llm_inv_61}. \sys follows the same broad view that an oracle can be represented as a precondition and postcondition, but applies this view to ISA specifications rather than application programs.

\section{Conclusion}
\label{s:conclusion}

\sys is a specification-guided framework for detecting ISA conformance bugs in emulators. 
The framework implements an advanced agentic workflow to extract architectural rules from specification manuals, enrich rules with metadata and background information, generate assembly tests and expected results, repair imprecise outputs, and validate behavior through emulator execution.
Our evaluation on RISC-V shows that \sys recovers \bugOldEverything previously known QEMU bugs and produces \bugNew new manually validated and reported ISA conformance bugs across QEMU, RVVM, and Renode.
\sys significantly outperforms baseline agentic workflows on specification coverage, test accuracy, detection effectiveness and cost-effectiveness analysis. 
%

\section*{Acknowledgment}
%
We thank all the ICSE reviewers for their insightful comments, which significantly improved our work. 
Xusheng Xiao and Adil Ahmad's work was partially supported by the U.S. National Science Foundation under the grants CCF-2318483 and the Cooperative Agreement No. 2543639, respectively.

\balance
\bibliographystyle{plain}
\interlinepenalty=1000000
\bibliography{ref,conf,p}

@string{SOSP      = { ACM Symposium on Operating Systems Principles (SOSP)}}

@string{FAST      = { USENIX Conference on File and Storage Technologies (FAST)}}

@string{ICSE      = { International Conference on Software Engineering (ICSE)}}

@string{FSE       = { ACM SIGSOFT Symposium on the Foundations of Software Engineering (FSE)}}

@string{ISSTA     = { International Symposium on Software Testing and Analysis (ISSTA)}}

@string{ASPLOS    = { ACM International Conference on Architectural Support for Programming Languages and Operating Systems (ASPLOS)}}

@string{NSDI      = { USENIX Symposium on Networked Systems Design and Implementation (NSDI)}}

@inproceedings{deeplog,
  Title = {{Efficient Fine-Grained Kernel Auditing using Augmented Reference Behavior Analysis and Virtualized Selective Tracing}},
  Author = {Zhang, Chuqi and Faith, Spencer and Al-Qassas, Feras and Wensan Februanto, Theodorus and Liang, Zhenkai and Ahmad, Adil},
	Booktitle = {IEEE Symposium on Security and Privacy (Oakland)},
  Year = {2026}
}

@misc{wei2026supercoderassemblyprogramsuperoptimization,
      title={SuperCoder: Assembly Program Superoptimization with Large Language Models}, 
      author={Anjiang Wei and Tarun Suresh and Huanmi Tan and Yinglun Xu and Gagandeep Singh and Ke Wang and Alex Aiken},
      year={2026},
      eprint={2505.11480},
      archivePrefix={arXiv},
      primaryClass={cs.CL},
      url={https://arxiv.org/abs/2505.11480}, 
}

@inproceedings{malware-analysis1,
  author = {Paul Barford and Mike Blodgett},
  title = {{Toward Botnet Mesocosms}},
  booktitle = {First Workshop on Hot Topics in Understanding Botnets (HotBots
               07)},
  year = {2007},
  address = {Cambridge, MA},
  url = {https://www.usenix.org/conference/hotbots-07/toward-botnet-mesocosms},
  publisher = {USENIX Association},
  month = apr,
}

@inproceedings{malware-analysis2,
  author = {John, John P. and Moshchuk, Alexander and Gribble, Steven D. and Krishnamurthy, Arvind},
  title = {Studying Spamming Botnets Using Botlab},
  booktitle = {6th USENIX Symposium on Networked Systems Design and Implementation (NSDI 09)},
  year = {2009},
  pages = {291--306},
  publisher = {USENIX Association},
  address = {Boston, MA},
  url = {https://www.usenix.org/conference/nsdi-09/studying-spamming-botnets-using-botlab}
}

@inproceedings{malware-analysis3,
  author = {Kreibich, Christian and Weaver, Nicholas and Kanich, Chris and Cui,
            Weidong and Paxson, Vern},
  title = {{GQ: Practical Containment for Measuring Modern Malware Systems}},
  booktitle = {Proceedings of the ACM Internet Measurement Conference (IMC)},
  year = {2011},
}

@inproceedings{examiner,
  author = {Jiang, Muhui and Xu, Tianyi and Zhou, Yajin and Hu, Yufeng and Zhong
            , Ming and Wu, Lei and Luo, Xiapu and Ren, Kui},
  title = {EXAMINER: Automatically Locating Inconsistent Instructions between
           Real Devices and CPU Emulators for ARM},
  year = {2022},
  booktitle = {Proceedings of the 27th ACM International Conference on
               Architectural Support for Programming Languages and Operating
               Systems (ASPLOS)},
  location = {Lausanne, Switzerland},
}

@inproceedings{fastpokeemu,
  author = {Yan, Qiuchen and McCamant, Stephen},
  title = {{Fast PokeEMU: Scaling Generated Instruction Tests Using Aggregation
           and State Chaining}},
  year = {2018},
  booktitle = {Proceedings of the 14th ACM SIGPLAN/SIGOPS International
               Conference on Virtual Execution Environments (VEE)},
  location = {Williamsburg, VA, USA},
}

@inproceedings{emufuzzer,
  title = {{Testing CPU Emulators}},
  author = {Martignoni, Lorenzo and Paleari, Roberto and Roglia, Giampaolo Fresi
            and Bruschi, Danilo},
  booktitle = {Proceedings of the 18th International Symposium on Software
               Testing and Analysis (ISSTA)},
  year = {2009},
}

@misc{qemu,
  author = {{QEMU}},
  title = {QEMU opensource processor emulator},
  year = {2016},
  url = {http://wiki.qemu.org/Main\_Page},
}

@inproceedings{path,
author = {Martignoni, Lorenzo and McCamant, Stephen and Poosankam, Pongsin and Song, Dawn and Maniatis, Petros},
title = {Path-exploration lifting: hi-fi tests for lo-fi emulators},
year = {2012},
isbn = {9781450307598},
publisher = {Association for Computing Machinery},
address = {New York, NY, USA},
url = {https://doi.org/10.1145/2150976.2151012},
doi = {10.1145/2150976.2151012},
booktitle = {Proceedings of the Seventeenth International Conference on Architectural Support for Programming Languages and Operating Systems},
pages = {337–348},
numpages = {12},
location = {London, England, UK},
series = {ASPLOS XVII}
}

@inproceedings{kemufuzzer,
author = {Martignoni, Lorenzo and Paleari, Roberto and Fresi Roglia, Giampaolo and Bruschi, Danilo},
title = {Testing system virtual machines},
year = {2010},
isbn = {9781605588230},
publisher = {Association for Computing Machinery},
address = {New York, NY, USA},
url = {https://doi.org/10.1145/1831708.1831730},
doi = {10.1145/1831708.1831730},
booktitle = {Proceedings of the 19th International Symposium on Software Testing and Analysis},
pages = {171–182},
numpages = {12},
location = {Trento, Italy},
series = {ISSTA '10}
}

@INPROCEEDINGS{tempel,
author={Tempel, Sören and Brandt, Tobias and Lüth, Christoph and Dietrich, Christian and Drechsler, Rolf},
booktitle={2025 Design, Automation \& Test in Europe Conference (DATE)}, 
title={Accurate and Extensible Symbolic Execution of Binary Code Based on Formal ISA Semantics}, 
year={2025},
volume={},
number={},
pages={1-7},
doi={10.23919/DATE64628.2025.10993257}}

@inproceedings{amit,
author = {Amit, Nadav and Tsafrir, Dan and Schuster, Assaf and Ayoub, Ahmad and Shlomo, Eran},
title = {Virtual CPU validation},
year = {2015},
isbn = {9781450338349},
publisher = {Association for Computing Machinery},
address = {New York, NY, USA},
url = {https://doi.org/10.1145/2815400.2815420},
doi = {10.1145/2815400.2815420},
booktitle = {Proceedings of the 25th Symposium on Operating Systems Principles},
pages = {311–327},
numpages = {17},
location = {Monterey, California},
series = {SOSP '15}
}

@misc{intel_sdm,
author = {{Intel Corporation}},
title = {{Intel 64 and IA-32 Architectures Software Developer's Manual}},
howpublished = {\url{https://www.intel.com/content/www/us/en/developer/articles/technical/intel-sdm.html}}
}

@misc{riscv_isa_manual,
author = {{RISC-V International}},
title = {{RISC-V Instruction Set Manual}},
howpublished = {\url{https://github.com/riscv/riscv-isa-manual}}
}

@ARTICLE{examiner-pro,
author={Jiang, Muhui and Zheng, Xiaoye and Chang, Rui and Zhou, Yajin and Luo, Xiapu},
journal={IEEE Transactions on Software Engineering}, 
title={Examiner-Pro: Testing Arm Emulators Across Different Privileges}, 
year={2024},
volume={50},
number={11},
pages={2786-2806},
doi={10.1109/TSE.2024.3406900}}

@article{enhancing,
author = {Dakhama, Aidan and Even-Mendoza, Karine and Langdon, W. B. and Menéndez, Héctor D. and Petke, Justyna},
title = {Enhancing search-based testing with LLMs for finding bugs in system simulators},
journal = {Automated Software Engineering},
year = {2025},
volume = {32},
number = {2},
pages = {63},
doi = {10.1007/s10515-025-00531-7},
url = {https://doi.org/10.1007/s10515-025-00531-7}
}

@misc{qemu-system-emulation,
author = {{The QEMU Project Developers}},
title = {{QEMU System Emulation}},
howpublished = {\url{https://www.qemu.org/docs/master/system/index.html}}
}

@misc{spike,
author = {{RISC-V Software Collaboration}},
title = {{RISC-V ISA Simulator}},
howpublished = {\url{https://github.com/riscv-software-src/riscv-isa-sim}}
}

@misc{rvvm,
author = {{RVVM Contributors}},
title = {{RVVM}},
howpublished = {\url{https://github.com/lekkit/rvvm}}
}

@misc{renode,
author = {{Renode Contributors}},
title = {{Renode}},
howpublished = {\url{https://github.com/renode/renode}}
}

@misc{fm-agent,
  title        = {{FM-Agent}: Scaling Formal Methods to Large Systems via {LLM}-Based Hoare-Style Reasoning},
  author       = {Ding, Haoran and Wang, Zhaoguo and Chen, Haibo},
  year         = {2026},
  note         = {arXiv:2604.11556 [cs.SE]}
}

@article{lost-in-the-middle,
title = "Lost in the Middle: How Language Models Use Long Contexts",
author = "Liu, Nelson F.  and
Lin, Kevin  and
Hewitt, John  and
Paranjape, Ashwin  and
Bevilacqua, Michele  and
Petroni, Fabio  and
Liang, Percy",
journal = "Transactions of the Association for Computational Linguistics",
volume = "12",
year = "2024",
address = "Cambridge, MA",
publisher = "MIT Press",
url = "https://aclanthology.org/2024.tacl-1.9/",
doi = "10.1162/tacl_a_00638",
pages = "157--173"
}

@misc{isa_definition,
author = {{Arm Ltd.}},
title = {{What is an Instruction Set Architecture (ISA)?}},
howpublished = {\url{https://www.arm.com/glossary/isa}}
}

@inproceedings{llm_assert_16,
author = {Yinghao Chen and Zehao Hu and Chen Zhi and Junxiao Han and Shuiguang Deng and Jianwei Yin},
title = {{ChatUniTest}: A Framework for {LLM}-Based Test Generation},
booktitle = {Companion Proceedings of the 32nd ACM International Conference on the Foundations of Software Engineering},
pages = {572--576},
year = {2024},
doi = {10.1145/3663529.3663801}
}

@article{llm_assert_17,
author = {Arghavan Moradi Dakhel and Amin Nikanjam and Vahid Majdinasab and Foutse Khomh and Michel C. Desmarais},
title = {Effective Test Generation Using Pre-Trained Large Language Models and Mutation Testing},
journal = {Information and Software Technology},
volume = {171},
pages = {107468},
year = {2024},
doi = {10.1016/j.infsof.2024.107468}
}

@inproceedings{llm_assert_18,
author = {Elizabeth Dinella and Gabriel Ryan and Todd Mytkowicz and Shuvendu K. Lahiri},
title = {{TOGA}: A Neural Method for Test Oracle Generation},
booktitle = {Proceedings of the 44th IEEE/ACM International Conference on Software Engineering},
pages = {2130--2141},
year = {2022},
doi = {10.1145/3510003.3510141}
}

@article{llm_assert_28,
author = {Ishrak Hayet and Adam Scott and Marcelo d'Amorim},
title = {{ChatAssert}: {LLM}-Based Test Oracle Generation with External Tools Assistance},
journal = {IEEE Transactions on Software Engineering},
volume = {51},
number = {1},
pages = {305--319},
year = {2025},
doi = {10.1109/TSE.2024.3519159}
}

@article{llm_assert_30,
author = {Yibo He and Jiaming Huang and Hao Yu and Tao Xie},
title = {An Empirical Study on Focal Methods in Deep-Learning-Based Approaches for Assertion Generation},
journal = {Proceedings of the ACM on Software Engineering},
volume = {1},
number = {FSE},
pages = {1750--1771},
year = {2024},
doi = {10.1145/3660785}
}

@misc{llm_assert_31,
  author       = {Soneya Binta Hossain and Matthew Dwyer},
  title        = {{TOGLL}: Correct and Strong Test Oracle Generation with {LLMs}},
  year         = {2024},
  howpublished = {arXiv preprint arXiv:2405.03786},
  note         = {\url{https://arxiv.org/abs/2405.03786}}
}

@misc{llm_assert_40,
author = {Michael Konstantinou and Renzo Degiovanni and Mike Papadakis},
title = {Do {LLMs} Generate Test Oracles that Capture the Actual or the Expected Program Behaviour?},
year = {2024},
eprint = {2410.21136},
archivePrefix = {arXiv},
primaryClass = {cs.SE},
  note         = {\url{https://arxiv.org/abs/2410.21136}}
}

@inproceedings{llm_assert_45,
author = {Zhongxin Liu and Kui Liu and Xin Xia and Xiaohu Yang},
title = {Towards More Realistic Evaluation for Neural Test Oracle Generation},
booktitle = {Proceedings of the 32nd ACM SIGSOFT International Symposium on Software Testing and Analysis},
pages = {589--600},
year = {2023},
doi = {10.1145/3597926.3598080}
}

@inproceedings{llm_assert_53,
author = {Noor Nashid and Mifta Sintaha and Ali Mesbah},
title = {Retrieval-Based Prompt Selection for Code-Related Few-Shot Learning},
booktitle = {Proceedings of the 45th IEEE/ACM International Conference on Software Engineering},
pages = {2450--2462},
year = {2023},
doi = {10.1109/ICSE48619.2023.00205}
}

@misc{llm_assert_54,
author = {Chao Ni and Xiaoya Wang and Liushan Chen and Dehai Zhao and Zhengong Cai and Shaohua Wang and Xiaohu Yang},
title = {{CasModaTest}: A Cascaded and Model-Agnostic Self-Directed Framework for Unit Test Generation},
year = {2024},
eprint = {2406.15743},
archivePrefix = {arXiv},
primaryClass = {cs.SE},
  note         = {\url{https://arxiv.org/abs/2406.15743}}
}

@inproceedings{llm_assert_55,
author = {Pengyu Nie and Rahul Banerjee and Junyi Jessy Li and Raymond J. Mooney and Milos Gligoric},
title = {Learning Deep Semantics for Test Completion},
booktitle = {Proceedings of the 45th IEEE/ACM International Conference on Software Engineering},
pages = {2111--2123},
year = {2023},
doi = {10.1109/ICSE48619.2023.00178}
}

@misc{llm_assert_57,
author = {Wendkûuni C. Ouédraogo and Abdoul Kader Kaboré and Haoye Tian and Yewei Song and Anil Koyuncu and Jacques Klein and David Lo and Tegawendé F. Bissyandé},
title = {Large-Scale, Independent and Comprehensive Study of the Power of {LLMs} for Test Case Generation},
year = {2024},
eprint = {2407.00225},
archivePrefix = {arXiv},
primaryClass = {cs.SE},
  note         = {\url{https://arxiv.org/abs/2407.00225}}
}

@misc{llm_assert_59,
author = {Rangeet Pan and Myeongsoo Kim and Rahul Krishna and Raju Pavuluri and Saurabh Sinha},
title = {ASTER: Natural and Multi-language Unit Test Generation with LLMs},
year = {2024},
eprint = {2409.03093},
archivePrefix = {arXiv},
primaryClass = {cs.SE},
  note         = {\url{https://arxiv.org/abs/2409.03093}}
}

@misc{llm_assert_62,
author = {Juan Altmayer Pizzorno and Emery D. Berger},
title = {CoverUp: Effective High Coverage Test Generation for Python},
year = {2024},
eprint = {2403.16218},
archivePrefix = {arXiv},
primaryClass = {cs.SE},
  note         = {\url{https://arxiv.org/abs/2403.16218}}
}

@inproceedings{llm_assert_63,
author = {Nikitha Rao and Kush Jain and Uri Alon and Claire Le Goues and Vincent J. Hellendoorn},
title = {{CAT-LM}: Training Language Models on Aligned Code and Tests},
booktitle = {Proceedings of the 38th IEEE/ACM International Conference on Automated Software Engineering},
pages = {409--420},
year = {2023},
doi = {10.1109/ASE56229.2023.00193}
}

@article{llm_assert_64,
author = {Gabriel Ryan and Siddhartha Jain and Mingyue Shang and Shiqi Wang and Xiaofei Ma and Murali Krishna Ramanathan and Baishakhi Ray},
title = {Code-Aware Prompting: A Study of Coverage-Guided Test Generation in Regression Setting Using {LLM}},
journal = {Proceedings of the ACM on Software Engineering},
volume = {1},
number = {FSE},
pages = {951--971},
year = {2024},
doi = {10.1145/3643769}
}

@article{llm_assert_66,
author = {Max Sch{\"a}fer and Sarah Nadi and Aryaz Eghbali and Frank Tip},
title = {An Empirical Evaluation of Using Large Language Models for Automated Unit Test Generation},
journal = {IEEE Transactions on Software Engineering},
volume = {50},
number = {1},
pages = {85--105},
year = {2024},
doi = {10.1109/TSE.2023.3334955}
}

@article{llm_assert_70,
author = {Jiho Shin and Hadi Hemmati and Moshi Wei and Song Wang},
title = {Assessing Evaluation Metrics for Neural Test Oracle Generation},
journal = {IEEE Transactions on Software Engineering},
volume = {50},
number = {9},
pages = {2337--2349},
year = {2024},
doi = {10.1109/TSE.2024.3433463}
}

@misc{llm_assert_74,
author = {Wannita Takerngsaksiri and Rujikorn Charakorn and Chakkrit Tantithamthavorn and Yuan-Fang Li},
title = {PyTester: Deep Reinforcement Learning for Text-to-Testcase Generation},
year = {2024},
eprint = {2401.07576},
archivePrefix = {arXiv},
primaryClass = {cs.SE},
  note         = {\url{https://arxiv.org/abs/2401.07576}}
}

@misc{llm_assert_77,
author = {Michele Tufano and Dawn Drain and Alexey Svyatkovskiy and Shao Kun Deng and Neel Sundaresan},
title = {Unit Test Case Generation with Transformers and Focal Context},
year = {2020},
eprint = {2009.05617},
archivePrefix = {arXiv},
primaryClass = {cs.SE},
  note         = {\url{https://arxiv.org/abs/2009.05617}}
}

@inproceedings{llm_assert_78,
author = {Michele Tufano and Dawn Drain and Alexey Svyatkovskiy and Neel Sundaresan},
title = {Generating Accurate Assert Statements for Unit Test Cases Using Pretrained Transformers},
booktitle = {IEEE/ACM International Conference on Automation of Software Test},
pages = {54--64},
year = {2022},
doi = {10.1145/3524481.3527220}
}

@inproceedings{llm_assert_81,
author = {Hailong Wang and Tongtong Xu and Bei Wang},
title = {Deep Multiple Assertions Generation},
booktitle = {Proceedings of the 2024 IEEE/ACM First International Conference on AI Foundation Models and Software Engineering},
pages = {1--11},
year = {2024},
doi = {10.1145/3650105.3652293}
}

@inproceedings{llm_assert_84,
author = {Cody Watson and Michele Tufano and Kevin Moran and Gabriele Bavota and Denys Poshyvanyk},
title = {On Learning Meaningful Assert Statements for Unit Test Cases},
booktitle = {Proceedings of the 42nd International Conference on Software Engineering},
pages = {1398--1409},
year = {2020},
doi = {10.1145/3377811.3380429}
}

@article{llm_assert_91,
author = {Zhiqiang Yuan and Mingwei Liu and Shiji Ding and Kaixin Wang and Yixuan Chen and Xin Peng and Yiling Lou},
title = {Evaluating and Improving {ChatGPT} for Unit Test Generation},
journal = {Proceedings of the ACM on Software Engineering},
volume = {1},
number = {FSE},
pages = {1703--1726},
year = {2024},
doi = {10.1145/3660783}
}

@article{llm_assert_94,
author = {Quanjun Zhang and Weifeng Sun and Chunrong Fang and Bowen Yu and Hongyan Li and Meng Yan and Jianyi Zhou and Zhenyu Chen},
title = {Exploring Automated Assertion Generation via Large Language Models},
journal = {ACM Transactions on Software Engineering and Methodology},
year = {2024},
doi = {10.1145/3699598}
}

@misc{llm_assert_96,
title={Multi-agent Assisted Automatic Test Generation for Java JSON Libraries}, 
author={Sinan Wang and Zhiyuan Zhong and Shaojin Wen and Yepang Liu},
year={2025},
eprint={2410.09414},
archivePrefix={arXiv},
primaryClass={cs.SE},
  note         = {\url{https://arxiv.org/abs/2410.09414}}
}

@misc{llm_mr_47,
author = {Quang-Hung Luu and Huai Liu and Tsong Yueh Chen},
title = {Can {ChatGPT} Advance Software Testing Intelligence? An Experience Report on Metamorphic Testing},
year = {2023},
eprint = {2310.19204},
archivePrefix = {arXiv},
primaryClass = {cs.SE},
  note         = {\url{https://arxiv.org/abs/2310.19204}}
}

@inproceedings{llm_mr_71,
author = {Seung Yeob Shin and Fabrizio Pastore and Domenico Bianculli and Alexandra Baicoianu},
title = {Towards Generating Executable Metamorphic Relations Using Large Language Models},
booktitle = {Quality of Information and Communications Technology},
pages = {126--141},
publisher = {Springer Nature},
year = {2024}
}

@inproceedings{llm_mr_89,
author = {Congying Xu and Songqiang Chen and Jiarong Wu and Shing-Chi Cheung and Valerio Terragni and Hengcheng Zhu and Jialun Cao},
title = {{MR-Adopt}: Automatic Deduction of Input Transformation Function for Metamorphic Testing},
booktitle = {Proceedings of the 39th IEEE/ACM International Conference on Automated Software Engineering},
pages = {557--569},
year = {2024},
doi = {10.1145/3691620.3696020}
}

@inproceedings{llm_mr_95,
author = {Yifan Zhang and Dave Towey and Matthew Pike},
title = {Automated Metamorphic-Relation Generation with {ChatGPT}: An Experience Report},
booktitle = {Proceedings of the 47th IEEE Annual Computers, Software, and Applications Conference},
pages = {1780--1785},
year = {2023},
doi = {10.1109/COMPSAC57700.2023.00275}
}

@article{llm_inv_19,
author = {Madeline Endres and Sarah Fakhoury and Saikat Chakraborty and Shuvendu K. Lahiri},
title = {Can Large Language Models Transform Natural Language Intent into Formal Method Postconditions?},
journal = {Proceedings of the ACM on Software Engineering},
volume = {1},
number = {FSE},
pages = {1889--1912},
year = {2024},
doi = {10.1145/3660791}
}

@inproceedings{llm_inv_61,
author = {Kexin Pei and David Bieber and Kensen Shi and Charles Sutton and Pengcheng Yin},
title = {Can Large Language Models Reason about Program Invariants?},
booktitle = {Proceedings of the International Conference on Machine Learning},
series = {Proceedings of Machine Learning Research},
volume = {202},
pages = {27496--27520},
publisher = {PMLR},
year = {2023},
url = {https://proceedings.mlr.press/v202/pei23a.html}
}

@misc{llm_inv_88,
author = {Danning Xie and Byungwoo Yoo and Nan Jiang and Mijung Kim and Lin Tan and Xiangyu Zhang and Judy S. Lee},
title = {How Effective are Large Language Models in Generating Software Specifications?},
year = {2023},
eprint = {2306.03324},
archivePrefix = {arXiv},
primaryClass = {cs.SE},
  note         = {\url{https://arxiv.org/abs/2306.03324}}
}

@misc{llm_exception_93,
author = {Jiyang Zhang and Yu Liu and Pengyu Nie and Junyi Jessy Li and Milos Gligoric},
title = {exLong: Generating Exceptional Behavior Tests with Large Language Models},
year = {2024},
eprint = {2405.14619},
archivePrefix = {arXiv},
primaryClass = {cs.SE},
  note         = {\url{https://arxiv.org/abs/2405.14619}}
}

@misc{opentitan_qemu,
author = {{OpenTitan}},
title = {{Using QEMU}},
howpublished = {\url{https://opentitan.org/earlgrey_1.0.0/book/third_party/qemu/index.html}},
note = {Accessed: 2026-06-16}
}

@inproceedings{chain,
author = {Wei, Jason and Wang, Xuezhi and Schuurmans, Dale and Bosma, Maarten and ichter, brian and Xia, Fei and Chi, Ed and Le, Quoc V and Zhou, Denny},
booktitle = {Advances in Neural Information Processing Systems},
editor = {S. Koyejo and S. Mohamed and A. Agarwal and D. Belgrave and K. Cho and A. Oh},
pages = {24824--24837},
publisher = {Curran Associates, Inc.},
title = {Chain-of-Thought Prompting Elicits Reasoning in Large Language Models},
url = {https://proceedings.neurips.cc/paper_files/paper/2022/file/9d5609613524ecf4f15af0f7b31abca4-Paper-Conference.pdf},
volume = {35},
year = {2022}
}

@inproceedings{cost_llm,
author = {Batole, Fraol and OBrien, David and Nguyen, Tien N. and Dyer, Robert and Rajan, Hridesh},
title = {An LLM-Based Agent-Oriented Approach for Automated Code Design Issue Localization},
year = {2025},
isbn = {9798331505691},
publisher = {IEEE Press},
url = {https://doi.org/10.1109/ICSE55347.2025.00100},
doi = {10.1109/ICSE55347.2025.00100},
booktitle = {Proceedings of the IEEE/ACM 47th International Conference on Software Engineering},
pages = {1320–1332},
numpages = {13},
location = {Ottawa, Ontario, Canada},
series = {ICSE '25}
}

@misc{openrouter,
title        = {{OpenRouter}},
author       = {{OpenRouter}},
year         = {2026},
howpublished = {\url{https://openrouter.ai/}}
}

@misc{xv6,
author       = {{MIT PDOS}},
title        = {{xv6-riscv: Xv6 for RISC-V}},
howpublished = {\url{https://github.com/mit-pdos/xv6-riscv}},
}

@InProceedings{isla,
author="Armstrong, Alasdair
and Campbell, Brian
and Simner, Ben
and Pulte, Christopher
and Sewell, Peter",
editor="Silva, Alexandra
and Leino, K. Rustan M.",
title="Isla: Integrating Full-Scale ISA Semantics and Axiomatic Concurrency Models",
booktitle="Computer Aided Verification",
year="2021",
publisher="Springer International Publishing",
address="Cham",
pages="303--316",
isbn="978-3-030-81685-8"
}

@misc{nasa_hpsc_faq,
author = {{National Aeronautics and Space Administration}},
title = {{NASA High Performance Spaceflight Computing (HPSC) Processor: Frequently Asked Questions (FAQ)}},
howpublished = {\url{https://www.nasa.gov/wp-content/uploads/2024/07/hpsc-frequently-asked-questions-short-list-final-07112024.pdf}},
year = {2024},
note = {Release date: July 11, 2024}
}

@misc{zephyr_qemu_riscv64,
author = {{Zephyr Project}},
title = {{QEMU Emulation for RISCV64}},
howpublished = {\url{https://docs.zephyrproject.org/latest/boards/qemu/riscv64/doc/index.html}},
}

@misc{opentitan_qemu_2,
author = {{OpenTitan Contributors}},
title = {{Using QEMU}},
howpublished = {\url{https://opentitan.org/earlgrey_1.0.0/book/third_party/qemu/index.html}},
}

@misc{symbolic_for_llm,
title={Can Large Language Models Reason About Complex Execution Paths? An Empirical Study on Python}, 
author={Wenhan Wang and Kaibo Liu and Zeyu Sun and An Ran Chen and Ge Li and Gang Huang and Lei Ma},
year={2026},
eprint={2511.18288},
archivePrefix={arXiv},
primaryClass={cs.SE},
  note         = {\url{https://arxiv.org/abs/2511.18288}}
}

@article{symbolic_for_llm_2,
author = {Li, Yihe and Meng, Ruijie and Duck, Gregory J.},
title = {Large Language Model Powered Symbolic Execution},
year = {2025},
issue_date = {October 2025},
publisher = {Association for Computing Machinery},
address = {New York, NY, USA},
volume = {9},
number = {OOPSLA2},
url = {https://doi.org/10.1145/3763163},
doi = {10.1145/3763163},
journal = {Proc. ACM Program. Lang.},
month = oct,
articleno = {385},
numpages = {29}
}

@misc{qemu_github_repo,
author       = {{QEMU Project Developers}},
title        = {{QEMU}},
howpublished = {\url{https://github.com/qemu/QEMU}},
note         = {Official QEMU GitHub mirror},
year         = {2026},
urldate      = {2026-06-26}
}

@misc{oldbug,
author       = {Chen, Yi},
title        = {{target/riscv: fix H extension TVM trap}},
howpublished = {\url{https://github.com/qemu/qemu/commit/d6db7c975e2e0d60850043ea8f208dd446a61d0a}},
year         = {2023},
month        = may,
note         = {QEMU commit d6db7c975e2e0d60850043ea8f208dd446a61d0a; fixes RISC-V H extension TVM trap behavior}
}

@misc{riscv_opcodes,
author       = {{RISC-V International}},
title        = {{RISC-V Opcodes}},
howpublished = {\url{https://github.com/riscv/riscv-opcodes}}
}

@misc{riscv_unified_db,
author       = {{RISC-V International}},
title        = {{RISC-V Unified Database}},
howpublished = {\url{https://github.com/riscv/riscv-unified-db}}
}

@misc{qemu_mstatus_tw_tsr_2020,
    author       = {Richardson, Alex},
    title        = {{target/riscv: Fix definition of MSTATUS\_TW and MSTATUS\_TSR}},
    year         = {2020},
    month        = dec,
    howpublished = {GitHub commit, QEMU},
    note         = {Commit 529577457cbba9e429af629c46204f63e50fa832},
    url          = {https://github.com/qemu/qemu/commit/529577457cbba9e429af629c46204f63e50fa832}
}

@misc{qemu_version,
  author       = {{QEMU Project}},
  title        = {{QEMU commit 30e8a06: Merge tag 'net-pull-request' into staging}},
  year         = {2026},
  howpublished = {\url{https://github.com/qemu/qemu/commit/30e8a06b64aa58a3990ba39cb5d09531e7d265e0}},
  note         = {Commit 30e8a06b64aa58a3990ba39cb5d09531e7d265e0}
}

@misc{rvvm_version,
  author       = {{RVVM Project}},
  title        = {{RVVM commit 07f4344: core: Move RVVM infrastructure to src/core}},
  year         = {2026},
  howpublished = {\url{https://github.com/LekKit/RVVM/commit/07f43440469285b923cc65ce76862fa27ad0653e}},
  note         = {Commit 07f43440469285b923cc65ce76862fa27ad0653e}
}

@misc{renode_version,
  author       = {{Renode Project}},
  title        = {{Renode commit 44cb170: SystemCPeripheral: Unify native and socket implementation}},
  year         = {2026},
  howpublished = {\url{https://github.com/renode/renode/commit/44cb1701862f14e87396cee3320ec1695570b4b1}},
  note         = {Commit 44cb1701862f14e87396cee3320ec1695570b4b1}
}

\end{document}